\documentclass[fleqn,usenatbib]{mnras}

\usepackage{newtxtext,newtxmath}

\usepackage[T1]{fontenc}

\DeclareRobustCommand{\VAN}[3]{#2}
\let\VANthebibliography\thebibliography
\def\thebibliography{\DeclareRobustCommand{\VAN}[3]{##3}\VANthebibliography}

\usepackage{graphicx}	
\graphicspath{{./figures/}}
\usepackage{amsmath}	
\usepackage{subcaption}
\usepackage{multirow}
\newcommand{\mathd}{\mathrm{d}}

\newcommand{\per}[1]{\mathrm{#1}^{-1}}
\newcommand{\cgslum}{\mathrm{erg}\ \per{s}}

\newcommand{\keV}{\mathrm{keV}}

\newcommand{\solarM}{\mathrm{M}_{\odot}}

\newcommand{\xmm}{{\it XMM-Newton} }
\newcommand{\nustar}{{\it NuSTAR} }
\newcommand{\swift}{{\it Swift} }

\newcommand{\boldtheta}{\boldsymbol{\theta}}

\title[Stable Super-Orbital Clock in NGC~5907~ULX-1]{A Stable Super-Orbital Clock in NGC~5907~ULX-1}

\author[N. Brice et al.]{
Nabil Brice,$^{1}$\thanks{E-mail: nabil.brice2@herts.ac.uk}
Dominic J. Walton,$^{1}$
Felix F\"{u}rst$,^{2}$
Matthew J. Middleton$,^{3}$
Andrea Belfiore$,^{4,5}$
\newauthor
Chiara Salvaggio$,^{6}$
Ruben Salvaterra$,^{4}$
Natalie A. Webb$,^{7}$
Will Alston$,^{1}$
Andrew Fabian$,^8$
Murray Brightman$,^{9}$
\newauthor
Hannah Earnshaw$,^9$
Matteo Bachetti$,^{10}$
J\"{o}rn Wilms$,^{11}$
Andrew Ptak$,^{12,13}$
Tim P. Roberts$^{14}$
\\
$^{1}$Centre for Astrophysics Research, University of Hertfordshire, College Lane, Hatfield AL10 9AB, UK\\
$^{2}$European Space Astronomy Centre (ESAESAC), Operations Department, Villaneuva de la Cañada, E-28692 Madrid, Spain\\
$^{3}$School of Physics and Astronomy, University of Southampton, University Road, Southampton SO17 1BJ, UK\\
$^{4}$INAF -- Istituto di Astrofisica Spaziale e Fisica Cosmica di Milano, via A. Corti 12, I-20133 Milano, Italy \\
$^{5}$INAF -- Osservatorio Astronomico di Roma, via Frascati 33, I-00078 Monte
Porzio Catone, Italy\\
$^{6}$INAF -- Osservatorio Astronomico di Brera, via E. Bianchi 46, I-23807 Merate (LC), Italy\\
$^{7}$Institut de Recherche en Astrophysique et Planétologie, 9 Avenue du Colonel Roche, BP 44346\\
$^8$Institute of Astronomy, University of Cambridge, Madingley Road, Cambridge CB3 0HA, UK\\
$^{9}$Cahill Center for Astrophysics, California Institute of Technology, 1216 E California Boulevard, Pasadena, CA 91125, USA\\
$^{10}$INAF -- Osservatorio Astronomico di Cagliari, via della Scienza 5, I-09047 Selargius (CA), Italy\\
$^{11}$Dr. Karl Remeis-Observatory and Erlangen Centre for Astroparticle Physics, \\ Friedrich-Alexander-Universit\"{a}t Erlangen-N\"{u}rnberg, Sternwartstr. 7, 96049 Bamberg, Germany \\
$^{12}$NASA / Goddard Space Flight Center, 8800 Greenbelt Rd, Greenbelt, MD 20771, USA\\
$^{13}$Center for Astrophysical Sciences, William H. Miller III Department of Physics and Astronomy, Johns Hopkins University, Baltimore, Maryland 21218, USA\\
$^{14}$Centre for Extragalactic Astronomy, Department of Physics, Durham University, South Road, Durham DH13LE, UK\\
}

\date{Accepted XXX. Received YYY; in original form ZZZ}

\pubyear{2025}

\begin{document}
\label{firstpage}
\pagerange{\pageref{firstpage}--\pageref{lastpage}}
\maketitle

\begin{abstract}
The physical driver of super-orbital modulations in ultra-luminous X-ray pulsars (ULXPs) remains an open question. The candidate mechanisms can be distinguished by observation: Lense-Thirring precession of the super-critical disc is predicted to scale sensitively with the mass supply rate from the companion; neutron star free precession is set by the spin and ellipticity; tidally forced precession of a tilted outer disc depends primarily on the binary geometry. NGC~5907~ULX-1 -- the most luminous ULXP (peak $L_X \sim 10^{41}~\cgslum$) -- offers a direct test: it exhibited a $\sim 78~\mathd$ super-orbital modulation during a high-flux epoch ($\sim$2014--2017), entered an extended low-flux state associated with the propeller regime, then returned to high-flux activity ($\sim$2020--2023). We present a timing analysis of \swift XRT monitoring spanning both epochs and the evidence for a frequently occurring intermediate-flux state. Our joint epoch analysis yields a tightly constrained period, $P = 78.06 \pm 0.05~\mathd$, with the marginalised posterior for a phase offset between the two high-flux epochs peaking at zero and model comparison disfavouring any change in the phase of this cycle between these epochs. This challenges the Lense-Thirring interpretation, under which phase-coherence across the propeller episode would be a finely-tuned coincidence, and also constrains free precession, which would demand a changing ellipticity tuned to the observed spin-up. Tidal forcing of the precession by the binary companion is a promising alternative, since its clock is naturally insensitive to both the accretion rate and the spin evolution.
\end{abstract}


\section{Introduction}
Ultra-luminous X-ray sources (ULXs) are extragalactic off-nuclear point sources, defined by an apparent X-ray luminosity exceeding $10^{39}~\cgslum$. Almost all are thought to be stellar mass black holes or neutron stars accreting at super-Eddington rates --  a distinct accretion state from the typical sub-Eddington accretion states found in Galactic black hole binaries \citep{remillard2006} and X-ray pulsars \citep{mushtukov2023a}. The discovery of coherent pulsations on timescales of $\sim 1-100~\mathrm{s}$ in the ULXs M82 X-2 \citep{bachetti2014}, NGC7793~P13 \citep{furst2016, israel2017a}, NGC5907~ULX1 \citep{israel2017}, and others \citep{carpano2018, sathyaprakash2019, rodriguezcastillo2020, ducci2025}, has confirmed that at least some fraction of ULXs are powered by neutron star accretors, and that these sources can appear to exceed their Eddington limits by extremely large factors (up to $\sim 500$). The relative contributions of intrinsic super-Eddington emission and geometric beaming to their apparent luminosities remains uncertain.

In super-critical accretion models, the disc becomes geometrically thick and launches optically thick outflows from within the spherization radius $R_\mathrm{sph}$ \citep{poutanen2007}. A central funnel can geometrically beam the radiation escaping from the inner accretion flow, enhancing the apparent luminosity for a favourably positioned observer \citep{king2009}. This dependence on viewing angle provides a way for changes in the orientation of the disc and outflow to produce substantial flux modulations, even without corresponding changes in the mass supply \citep{middleton2015, dauser2017}.

Long-term, regular monitoring of ULXs has revealed modulations in the X-ray light curves on timescales of tens to hundreds of days in some cases \citep[][]{pinto2023, king2023}. Where a shorter orbital period ($\sim$ few days) has been independently measured, these longer modulations are identified as super-orbital in origin, and so are generally expected to arise from some kind of precession of the accretion flow, by analogy with the super-orbital periods seen in sub-Eddington X-ray binaries (see \citealt{kotze2012} for a review). An approximate scaling between super-orbital and orbital periods has also been reported across several classes of binaries containing discs, including in ULXs \citep{townsend2020} but the underlying mechanisms may differ between these systems. In ULXs, such super-orbital periods appear to be common among the ULXP population in particular, having been identified in M82~X-2 \citep{brightman2019}, NGC~5907~ULX1 \citep{walton2016}, M51~ULX-7 \citep{vasilopoulos2020}.

To explain the super-orbital variability phenomenon in ULXs, \cite{middleton2018} proposed Lense-Thirring driven precession of the super-critical disc and its optically thick outflow, changing the funnel axis direction with respect to the observer line of sight over the precession cycle. This mechanism is applicable to both black hole and neutron star accretors, and it links the observed modulations to the changing orientation of the super-critical flow. However, for a neutron star accretor, this scenario requires the neutron star magnetic field to exert a negligible influence relative to the Lense-Thirring torque on the geometrically thick super-critical accretion flow, which is satisfied if the neutron star is only weakly magnetised ($B \lesssim 10^{11}~\mathrm{G}$) or if the geometrically thick disc is effectively self-shielded from the neutron star magnetic field \citep{middleton2018}.

An alternative mechanism proposed for the origin of the super-orbital modulations is free precession caused by an ellipticity of the neutron star body \citep{vasilopoulos2020}. Only a small deformation, misaligned from the spin axis, is required for the precession period to fall in the observed range of tens to hundreds of days. Free precession was first proposed for the Galactic X-ray pulsar Her X-1 \citep{brecher1972}, and has since been argued to be the underlying clock setting the $\sim 35~\mathd$ super-orbital period \citep{truemper1986, postnov2013, heyl2024}, while obscuration of the X-ray emitting regions on the stellar surface by the precessing disc gives rise to the observed X-ray modulations \citep{katz1973, gerend1976, shakura1999, kuster2005}. A similar occultation by the precessing disc (or its outflows) may also operate in ULXPs, particularly in sources with very large super-orbital amplitudes. Two additional routes by which the precessing stellar body may produce the X-ray modulation are available in ULXPs: directly, through the changing orientation of the accretion column with respect to our line of sight, or indirectly, by steering the inner disc and the collimating outflows through magnetic torques \citep[see][for the thin disc case]{lai1999}.

Thus, the two potential mechanisms that are driven by the neutron star itself can correspond to different magnetic field regimes: the Lense-Thirring requires the neutron star magnetic field to exert a negligible influence on the super-critical flow, while free precession requires a sufficiently strong field to couple the flow to the precessing stellar body, if beaming is necessary. Nonetheless, for both mechanisms, the driving torque is generated from the spin of the accretor, so the precession period is expected to track the spin period. The Lense-Thirring mechanism is distinguishable in its additional sensitivity to the structure of the super-critical disc, and subsequently the Lense-Thirring precession period depends also on the mass supply at very large radius, $\dot M_0$ \citep{middleton2018, middleton2019}.

A third possibility for the origin of super-orbital modulations comes from the tidal forces resulting from the donor star's orbital motion. For a disc tilted with respect to the orbital plane, a retrograde precession of the outer disc can be induced by the quadrupole of the companion's gravitational potential \citep{katz1973, larwood1998}. This mechanism has been previously invoked to explain the super-orbital periods of Galactic X-ray binaries \citep[see][]{kotze2012}, including the super-critical source SS433 \citep{katz1973, cherepashchuk2018}. In contrast to mechanisms where precession is generated by the accretor's spin, the tidally forced precession period is set by the binary geometry: the mass ratio, the orbital separation, and the outer disc truncation radius. It is thus independent of both the spin evolution and the accretion state of the neutron star.

NGC~5907~ULX-1 offers an opportunity to discriminate between these scenarios. It is the most luminous known ULXP (peak $L_\mathrm{X} \sim 10^{41}~\cgslum$, $\sim 500$ times the neutron star Eddington limit; \citealt{israel2017, furst2017}), with a spin period $\sim 1~\mathrm{s}$, an orbital period of $\sim 5.7~\mathd$ \citep{belfiore2024}, and a well-established $\sim 78~\mathd$ super-orbital modulation detected during a sustained high-flux epoch from 2014 to mid-2017 \citep{walton2016}. The source subsequently entered an extended low-flux state, interpreted as a transition to the propeller regime based on the concurrent secular spin-down, before returning to high-flux activity between 2020--2023 and resuming secular spin-up \citep{furst2023}. This series of events provides a unique opportunity to test the nature of the torque driving the super-orbital precession in NGC~5907~ULX-1. The propeller interpretation implies that $\dot M_0$ dropped by at least a factor of a few \citep{furst2023}, so the phase-connection of the super-orbital cycles across this interval directly tests any clock that depends on $\dot M_0$. The Lense-Thirring period should have changed drastically during such an episode, or potentially even ceased altogether if the disc became sub-Eddington, since the Lense-Thirring scenario relies on a super-critical inner flow precessing independently of the outer disc \citep{middleton2018}. Alternatively, both free precession and tidal forcing would continue uninterrupted over this event, despite the reduction in $\dot M_0$, resulting in a phase-coherent modulation. 

The spin evolution provides a second, independent discriminant: the spin period decreased by $\approx 17\%$ during the first high-flux epoch alone \citep{furst2023}, and since the Lense-Thirring and free precession periods are both proportional to it, both mechanisms predict a corresponding change in the super-orbital period that a sufficiently precise timing analysis can detect. In contrast, super-orbital modulations driven by tidally forced precession should show a stable, unchanging periodicity.

In this paper, we present a timing analysis of the \swift XRT monitoring campaign of NGC~5907~ULX-1, spanning both high-flux epochs, with the aim of establishing whether the super-orbital clock is stable in period and phase across the intervening low-flux interval. We give an overview of the timing data in \S\ref{sec:data}, present our timing analysis and results in \S\ref{sec:analysis}, discuss the implications in \S\ref{sec:discussion}, and conclude in \S\ref{sec:conclusion}.

\section{Timing Data}
\label{sec:data}
Since 2014 April 14, the {\it Neil Gehrels Swift Observatory} ({\it Swift}; \citealt{gehrels2004}) has monitored NGC 5907 ULX-1 on a $\sim$weekly cadence with an average exposure of $\sim2~\mathrm{ks}$ per observation, accumulating a total of 897 observations through 2026 February 4. Observations were made in the $0.3-10~\keV$ energy band with the \swift X-ray Telescope (XRT; \citealt{burrows2005}) in the photon-counting mode. We extracted the X-ray light curve through the online \swift processing pipeline\footnote{\url{https://www.swift.ac.uk/user_objects/}} \citep{evans2007, evans2009}, centering the source region on the J2000 (ICRS) coordinates $\mathrm{RA}=228.9942^\circ$, $\mathrm{Dec}=56.3028^\circ$ and using per-observation binning.

To estimate the background contribution within the source region, the pipeline takes an annulus (inner radius of 142\arcsec and outer radius of 260\arcsec) centred on the source position while excluding other sources detected in the field, and then scales the count-rate to the appropriate area \citep{evans2007}. For observations in which the source is detected at more than $2\sigma$ above the background, the pipeline gives the background-subtracted count-rates, with the uncertainties (including any systematics) propagated accordingly. Otherwise, the pipeline reports a Bayesian $2\sigma$ upper limit, calculated following the method of \cite{kraft1991}. This occurs for 87 observations between MJD 56750 and MJD 60200.

\begin{figure*}
	\centering
	\includegraphics[width=\textwidth]{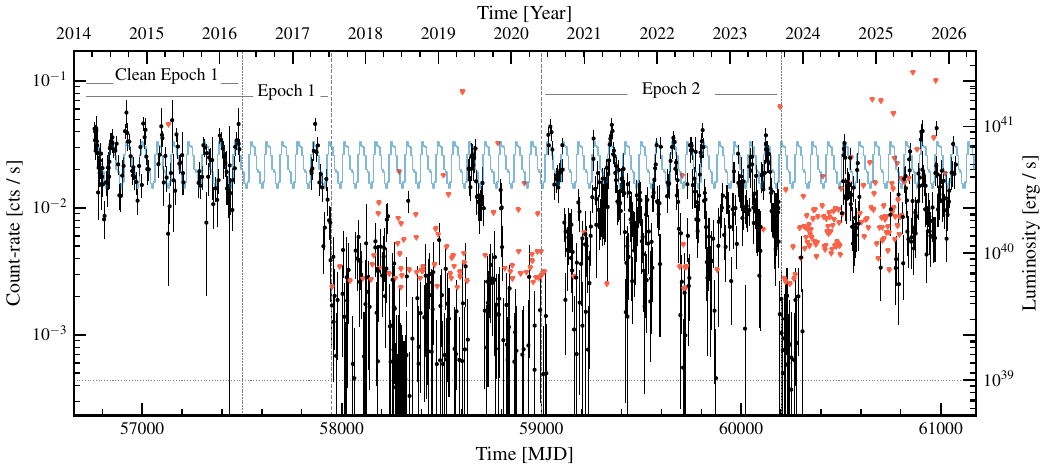}
	\caption{{\it Swift}-XRT $0.3-10~\keV$ light curve of NGC~5907~ULX-1 spanning the full monitoring campaign. Downward arrows indicate $2\sigma$ upper limits for observations in which the source is detected at less than $2\sigma$ above the background. Labeled intervals show the span of Epochs 1, 2, and the Clean Epoch 1. The blue curve shows the phase-folded averaged profile of the Clean Epoch 1 count-rates using the $78.1~\mathrm{d}$ period reported by \protect\cite{walton2016}, extrapolated across the full monitoring baseline to guide the eye.}
	\label{fig:full-lc}
\end{figure*}

The light curve of the full monitoring campaign is displayed in Figure~\ref{fig:full-lc}. By working directly with the counts and count-rates instead of luminosities, our analysis does not need to assume a spectral model. Nevertheless, in order to obtain a sense of scale for the light curve, we convert the XRT count-rate to flux using a conversion factor $\approx 6.5\times10^{-11}~\mathrm{erg~cm}^{-2}~\mathrm{s}^{-1}$ per $\mathrm{cts~s}^{-1}$ in the $0.3-10~\keV$ band, which was obtained by \cite{furst2023} from calibrating the XRT count-rates against contemporaneous \textit{XMM-Newton} spectra. At a distance of $17.1~\mathrm{Mpc}$ \citep{israel2017}, a count-rate of $10^{-2}~\mathrm{cts~s}^{-1}$ corresponds to $L_\mathrm{X} \approx 2 \times 10^{40}~\mathrm{erg~s}^{-1}$, placing the peak luminosity of $\sim 10^{41}~\mathrm{erg~s}^{-1}$ at $\sim 0.04~\mathrm{cts~s}^{-1}$. As the spectral shape of the source may vary between the flux states \citep[e.g.][]{furst2017}, the conversion factor should be regarded as indicative only.

We define two epochs that represent periods of sustained high flux: Epoch 1 from MJD $56750 - 57950$ (2014 April to 2017 July), and Epoch 2 from MJD $59000 - 60200$ (2020 May to 2023 September). Within Epoch 1, we isolate the initial high-flux interval from MJD $56750 - 57750$ (2014 April to 2016 December) used in the initial periodicity detection by \cite{walton2016}, and which contains no large observational gaps or low-flux intervals. We refer to this as Clean Epoch 1. The full Epoch 1 extends to MJD $57950$ to capture all high-flux cycles before the onset of persistent low-flux episode that started in $\sim$ mid 2017, and also to include low-flux observations for calibrating the Bayesian mixture model (see \S\ref{sec:analysis}). The temporal extent of each epoch is indicated in Figure~\ref{fig:full-lc}.

During the $\sim 1000$ day low-flux episode, the source briefly resumed high-flux activity at around MJD $58600-58700$ (mid-2019) for $\sim$ a single, isolated cycle (see Figure~\ref{fig:full-lc}). Additional high-flux observations were also obtained after Epoch 2, starting around MJD $60500$, but only for $\sim 4$ cycles of high-flux activity, in contrast to $\sim 10$ cycles of high-flux activity in both Epochs 1 and 2. These low cycle counts, combined with the noise already present in each observation, limit the statistical power for distinguishing persistent changes in the signal properties from cycle-to-cycle variations, such as the tentative departures from the averaged profile reported by \cite{walton2016}. We therefore restrict our timing and phase-coherence analysis to Epochs 1 and 2 only, but compare these additional intervals with the extrapolated joint ephemeris in Appendix \ref{app:check-joint}.

\section{Timing Analysis and Results}
\label{sec:analysis}
\subsection{Testing for Periodicity in Epoch 2}
\label{sec:l-statistic}
\begin{figure*}
	\centering
	\includegraphics[width=\linewidth]{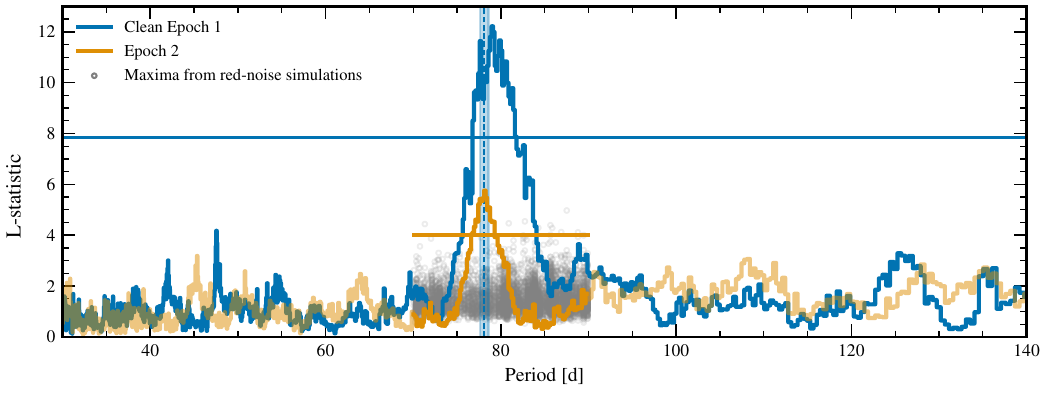}
	\caption{L-statistic periodograms for the Clean Epoch 1 (2014--2016, blue) and Epoch 2 (2020--2023, orange) light curve segments. The periodogram for Epoch 2 is extended to the full period range used in the search of Clean Epoch 1 for visual purposes only. The horizontal lines mark the estimated $3\sigma$ significance level from $10^5$ red-noise simulations. In the Epoch 2 case, the maximum L-statistic for these simulations is taken over the $70 - 90~\mathrm{d}$ period window of interest; circle markers in this window show the maximum L-statistic and associated period for each run. The vertical shaded strip shows the $78.1 \pm 0.5~\mathd$ confidence interval of the periodicity reported by \protect\cite{walton2016}, and the dashed vertical line indicating the $78.1~\mathd$ period.}
	\label{fig:l-statistic}
\end{figure*}

We began by addressing whether the per-observation (cf. $\sim 4~\mathrm{d}$ binned in \citealt{walton2016}) monitoring data obtained for this work recovers consistent results with the previously reported $78.1 \pm 0.5~\mathd$ ($1\sigma$ confidence interval) periodicity when the same analysis methods used by \cite{walton2016} are applied. To this end, we reproduced the periodicity search on the Clean Epoch 1 light curve using the L-statistic periodogram \citep{davies1990}, but modified to search over frequencies instead of periods directly. The L-statistic is computed from the background-subtracted count-rates (without use of their uncertainties), and therefore requires a count-rate measurement for each observation. We omit the observations reported as upper limits from this analysis (1 observation in Clean Epoch 1 and 12 observations in Epoch 2), leaving 123 and 283 observations in Clean Epoch 1 and Epoch 2, respectively. We tested 920 linearly sampled trial frequencies between periods of 30 and 140 days, folding the light curve into 10 phase bins at each trial frequency. The results are shown in the top panel of Figure~\ref{fig:l-statistic}.

Our periodicity search shows a maximum L-statistic of $L \approx 12.21$ in the periodogram at $79.0~\mathd$, which is offset from the $78.1 \pm 0.5~\mathrm{d}$ period reported by \cite{walton2016}. We verified that this was not due to our L-statistic implementation by applying the same search procedure to the original $4~\mathrm{d}$ binned light curve and recovering the published maximum at $78.1~\mathrm{d}$. Instead, the difference is associated with the changes to the \textit{Swift} data reduction and the choice of temporal binning. To also verify the significance of the periodicity under the per-observation binning, we simulated $10^5$ red-noise light curves with input power spectral density slopes of $1, 1.5, 2$ in the $\log$ count-rate \citep{uttley2002}. These simulations yielded a maximum L-statistic greater than the maximum of the real dataset in only $3$ instances (for a slope of $2$), thus showing the same $>3\sigma$ significance. Note, however, this does not represent an independent $3\sigma$ confirmation of the previously reported periodicity, since we used the same underlying data as \cite{walton2016}. Here, we only intend to show that the analysis is robust to systematic choices in the data reduction and temporal binning.

Epoch 2 presents an independent data set with which to test for the persistence of the super-orbital signal identified in Clean Epoch 1. We therefore computed the L-statistic periodogram for the Epoch 2 light curve separately, using the same procedure as described above. Since the period had already been established from Clean Epoch 1, we restricted this confirmatory search to a $20~\mathrm{d}$ period window around the previously identified signal, i.e. $70 - 90~\mathrm{d}$. The resulting periodogram (extended to the full range $30 - 140~\mathrm{d}$ for display purposes only) is shown in Figure~\ref{fig:l-statistic}.

The Epoch 2 periodogram shows a maximum L-statistic of $L \approx 5.75$. To assess its significance, we simulated $10^5$ red-noise light curves with the same sampling as the Epoch 2 observations and applied the identical period search to each simulated dataset. Only 4 simulations produced a maximum L-statistic (within the $70 - 90~\mathrm{d}$ search interval) greater than the one measured from the real data. This corresponds to an empirical significance $>3\sigma$.

Visual agreement (see Figure~\ref{fig:l-statistic}) between the periods recovered independently from Clean Epoch 1 and Epoch 2 provides evidence that the same $\sim 78~\mathrm{d}$ modulation persists after the intervening low-flux interval. In the following section, we use Bayesian modelling to characterise the periodic signal in greater detail and to test whether its period and phase evolution are consistent across the two epochs.

\subsection{Characterising the Signal}
\label{sec:bayesian}
Although the L-statistic periodogram provides preliminary evidence which suggests the persistence of a periodic signal across Clean Epoch 1 and Epoch 2, it has limited ability to accurately constrain parameters of interest in the signal, such as the phase, while accounting for the uncertainties in other nuisance parameters, such as the signal amplitude. Having established the presence of the X-ray period in both Epochs 1 and 2, we subsequently undertake a Bayesian inference analysis in order to determine the signal properties. In the following, the data from each observation is denoted by $D := ( C_S, T_{\mathrm{eff}}, \lambda_b )$, where $C_S$ is the total photon counts in the source region (including the contribution from the background), the $T_{\mathrm{eff}}$ is the effective exposure time of the observation (computed as the actual exposure time divided by the correction factor\footnote{\url{https://www.swift.ac.uk/xrt_curves/docs.php\#prods}}), and $\lambda_b$ is the background count-rate (which for simplicity we assume to be perfectly estimated from measuring the photon counts from the large background region, as done by \citealt{kraft1991}). By using the available photon counts directly and the Poisson likelihood, the Poisson counting statistics of the observations are appropriately accounted for without approximation (e.g. by a Gaussian likelihood). This also allows the observations reported as upper limits, which were omitted from the L-statistic analysis (\S\ref{sec:l-statistic}), to be included without additional assumptions. We used nested sampling \citep{skilling2004}, implemented via the \textsc{UltraNest} library \citep{buchner2021}, to obtain posterior distributions of the model parameters and the marginal likelihood (Bayesian evidence), $Z$, for each model. Nested sampling computes the evidence directly by integrating the likelihood over the prior parameter volume, which naturally accounts for the model complexity. We compare models using the logarithm of the Bayes factor, $\ln B_{12} = \ln Z_1 - \ln Z_2 = \Delta \ln Z$ rather than information-criteria such as the AIC or BIC.

To account for the observations that are not well described by the periodic modulation, particularly given the greater flux variability seen during Epoch 2 (see Figure~\ref{fig:full-lc}), we used a mixture model \citep{hogg2010} consisting of the periodic component and an outlier component. Assuming a constant prior probability of association with the outlier component across all observations, marginalisation over component assignment yields a mixture model likelihood expressed as a weighted sum of the component model likelihoods\footnote{An informal derivation is given by \protect\cite{foreman-mackey2014}.}:
\begin{align}
\mathcal{L}_\mathrm{m}(D | \boldtheta_\mathrm{p}, \boldtheta_\mathrm{o}, w) = \prod_i \left[ (1 - w) \mathcal{L}_\mathrm{p}(D_i|\boldtheta_\mathrm{p}) + w \mathcal{L}_\mathrm{o}(D_i | \boldtheta_\mathrm{o}) \right],
\label{eq:mixture-likelihood}
\end{align}
where $\mathcal{L}_\mathrm{m}, \mathcal{L}_\mathrm{p}, \mathcal{L}_\mathrm{o}$ are the likelihood functions for the mixture, periodic, and outlier models respectively; $D_i$ denotes the light curve data at time $t_i$, $D$ represents the complete light curve dataset, $\boldtheta_\mathrm{p}$ and $\boldtheta_\mathrm{o}$ are the parameter sets for the periodic and outlier models respectively, and $w$ is the outlier weight obtained from the prior probability. Rather than fixing the prior probability, $w$ can be treated as a free parameter and sampled within the full mixture model inference. For all subsequent mixture models, we used a constant count-rate model as the outlier model, which is described by a single parameter $\boldtheta_\mathrm{o} = \mu_\mathrm{o}$.

Motivated by the skewed phase-averaged profile of the Clean Epoch 1 light curve \citep{walton2016}, we tested two variants of the periodic model in our following analyses. First we assumed a simple sinusoid model, in which the count-rate contribution at time $t$ is given by $4$ parameters, $\boldtheta_\mathrm{p} = (\varphi_f, P, A_0, A_f)$:
\begin{align}
r_f(t) = A_0 \left[ 1 + A_f \sin\left( 2\pi\left(\frac{t - t_0}{P} + \varphi_f \right) \right) \right],
\label{eq:sine-model}
\end{align}
where $A_0$ is the mean count-rate, $A_f$ is the fractional modulation amplitude of the fundamental harmonic ($0< A_f < 1$), $P$ is the period (in days), and $\varphi_f$ is the initial phase ($0 \leq \varphi_f < 1$) at the reference time $t_0$. Second, to account for more complex signal shapes, we tested a periodic model with a second harmonic. In total, the second-harmonic model is described by $6$ parameters $\boldtheta_\mathrm{p} = (\varphi_f, \varphi_h, P, A_0, A_f, A_h)$:
\begin{align}
r_h(t) = r_f(t) + A_0 \left[ A_h \sin\left( 2\pi\left(2\frac{t - t_0}{P} + \varphi_h \right) \right) \right],
\label{eq:harmonic-model}
\end{align}
where $A_h$ and $\varphi_h$ are the fractional amplitude and phase of the second harmonic component, respectively (with $0 < A_h < 1$ and $0 \leq \varphi_h < 1$). We sampled $\boldtheta_\mathrm{p}$ using uniform priors for the phase parameters ($\varphi_f$ and $\varphi_h$) over a wrapped $[0, 1]$ interval, for the period over $[40, 110]$ days, and for the outlier weight over $[0,1]$; log-uniform priors for the mean count-rate $A_0$ and the fractional amplitudes over $[10^{-3}, 1]$. For the second-harmonic model, we constrained $A_f + A_h \leq 1$ by sampling a total amplitude and a partitioning fraction $A_h / (A_f + A_h)$. After sampling, we confirmed that these priors yielded posterior distributions without truncation resulting from the prior boundaries.

\subsubsection{Epoch 1 Reanalysis}
\label{sec:epoch1-reanalysis}
To verify our setup, we applied both mixture model variants to the full Epoch 1 light curve. The marginalised posterior distributions of the period give $P = 78.57^{+0.32}_{-0.29}~\mathd$ for the sinusoid model variant and $P = 78.60^{+0.26}_{-0.25}~\mathd$ for the second-harmonic model variant, where the range of periods are the central $90\%$ credible interval, i.e. excluding the tail $5\%$ at each end. Both estimates are consistent with the period interval reported by \cite{walton2016}, confirming that our mixture model is able to recover the known periodic signal.

The outlier model successfully identifies observations poorly described by the periodic modulation. Since the Epoch 1 light curve includes a segment of the decrease into the extended off-state from the final cycle in 2017, we expected the marginalised posterior distribution of the outlier weight to be non-negligible. Consistent with this expectation, $w = 0.10^{+0.10}_{-0.05}$ for the sinusoid model variant and $w = 0.09^{+0.07}_{-0.04}$ for the second-harmonic model variant. The corresponding outlier count-rate parameter is similar between the two models, with $\mu_\mathrm{o} = 1.2^{+0.4}_{-0.2} \times 10^{-2}~\mathrm{cts~s}^{-1}$ and $\mu_\mathrm{o} = 1.0^{+0.3}_{-0.2} \times 10^{-2}~\mathrm{cts~s}^{-1}$, respectively. Thus, the characteristic count-rate captures the comparatively faint observations (although still $\sim 2 \times 10^{40}~\mathrm{erg~s}^{-1}$ using the conversion factor given in \S\ref{sec:data}), including both those observations during the decline into the low-flux state and isolated low-count-rate observations that depart substantially from the periodic modulation.

Finally, Bayesian model comparison decisively favours the second-harmonic model variant, with $\Delta \ln Z \approx 6.42$, demonstrating the Epoch 1 modulation is non-sinusoidal. The posterior second-harmonic profile is asymmetric, with a relatively rapid rise and slower decline, qualitatively similar to the fast-rise-exponential-decay-like (FRED-like) phase-profile previously reported by \cite{walton2016}.

\subsubsection{Joint Analysis of Epochs 1 and 2}
\label{sec:epoch12-analysis}
\begin{figure*}
	\centering
	\includegraphics[width=\linewidth]{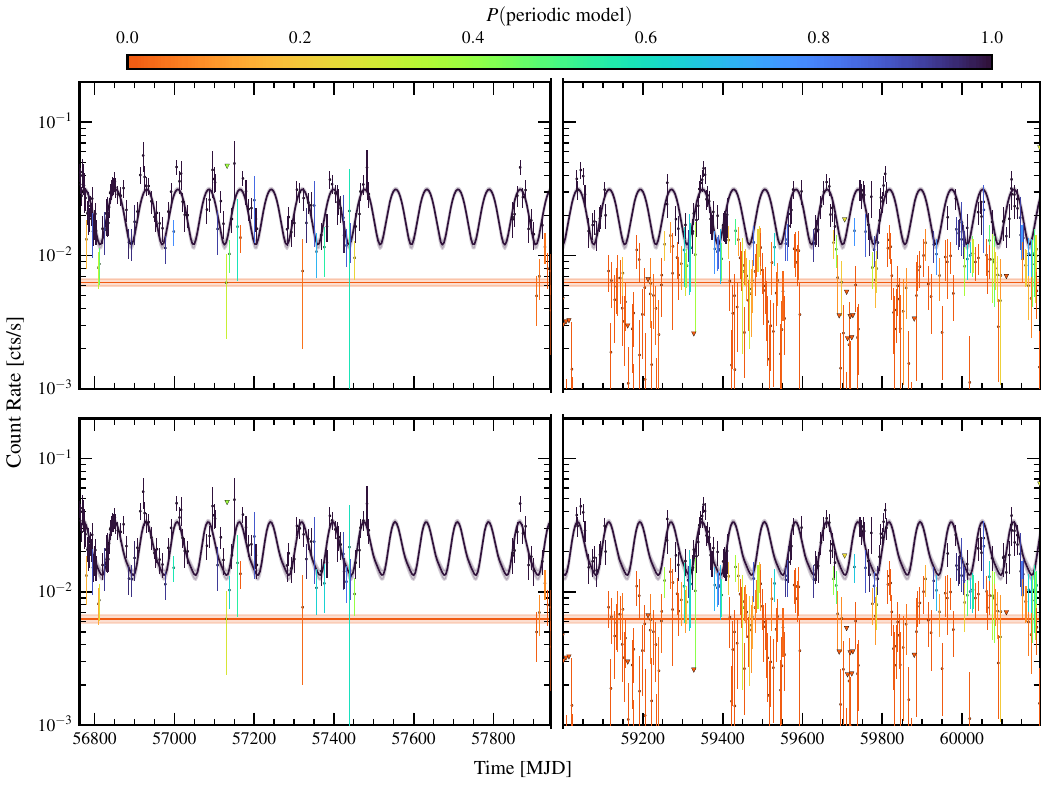}
	\caption{Joint Epoch 1 and Epoch 2 light curves with the posterior predictions of the mixture models. The Epochs 1 and 2 are shown in the left and right panels, respectively, with x-axis broken during the low-flux episode. The top and bottom panels show results for the simple sine model variant and the second-harmonic model variant, respectively. All models shown assume phase-coherence between Epochs 1 and 2. Light curve data points are shaded according to the marginalised posterior probability of belonging to the periodic model, with darker blue colours indicating a higher probability (see colour bar). Upper limits are shown as downward triangles. The solid lines show the predicted count-rate of the posterior median for the periodic model (dark blue) and the outlier constant count-rate model (dark red), with the surrounding shaded region representing the $90\%$ posterior credible interval.}
	\label{fig:epoch12-profile}
\end{figure*}

For our joint analysis of the Epoch 1 and Epoch 2 light curves, the model produces a single prediction spanning both epochs, with the periodic component maintaining phase coherence across the intervening low-flux state between epochs. As in \S\ref{sec:epoch1-reanalysis}, we again applied both mixture model variants (described above in \S\ref{sec:bayesian}). The resulting posterior prediction light curves are shown in Figure~\ref{fig:epoch12-profile}.

As Epoch 2 contains intermediate-flux states that dilute the periodic signal, we expected the outlier weights to increase compared with those found in the Epoch 1 reanalysis (see \S\ref{sec:epoch1-reanalysis}). The marginalised posteriors matched this expectation, with the sinusoid model variant yielding $w = 0.41\pm0.05$ and the second-harmonic model yielding $w = 0.41^{+0.04}_{-0.05}$. The corresponding characteristic count-rate of the outlier component is also consistent between the models, with $\mu_\mathrm{o} = 6.3^{+0.4}_{-0.4} \times 10^{-3}~\mathrm{cts~s}^{-1}$ for both, but it is lower than the value inferred from the Epoch 1 light curve alone. The consistency of these posteriors across both model variants also demonstrates the robustness of the intermediate-flux state identification.

The marginalised posterior distributions of the joint period are comparatively more constrained and with a shorter median period than the distribution from the Epoch 1 re-analysis (\S\ref{sec:epoch1-reanalysis}). In particular, the sinusoid model variant yields $P = 78.03^{+0.06}_{-0.05}~\mathrm{d}$, and the second-harmonic model variant yields $P = 78.06\pm0.05~\mathrm{d}$. Such improved constraints on the period provide additional evidence for the presence of a periodic signal in Epoch 2 that matches the periodicity of Epoch 1.

Finally, model comparison through the Bayes factor again decisively favours the second-harmonic model variant, with $\Delta \ln Z \approx 8.59$. Overall, the joint phase-profile is similar to the sharply peaked FRED-like shape as found in the reanalysis of Epoch 1.

\subsubsection{Phase-Coherence Analysis}
\label{sec:phase-coherence-analysis}
\begin{figure*}
    \centering
    \begin{subfigure}{\linewidth}
        \centering
        \includegraphics[width=\linewidth]{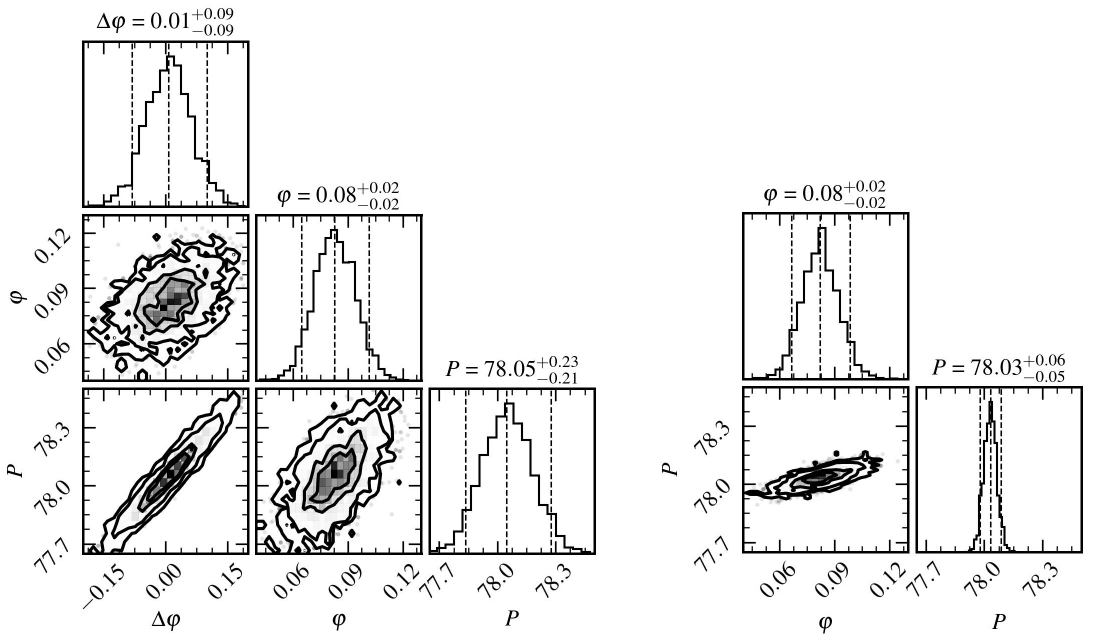}
        \caption{}
        \label{fig:jmsm_posteriors}
    \end{subfigure}
    
    \vspace{0.5cm}
    
    \begin{subfigure}{\linewidth}
        \centering
        \includegraphics[width=\linewidth]{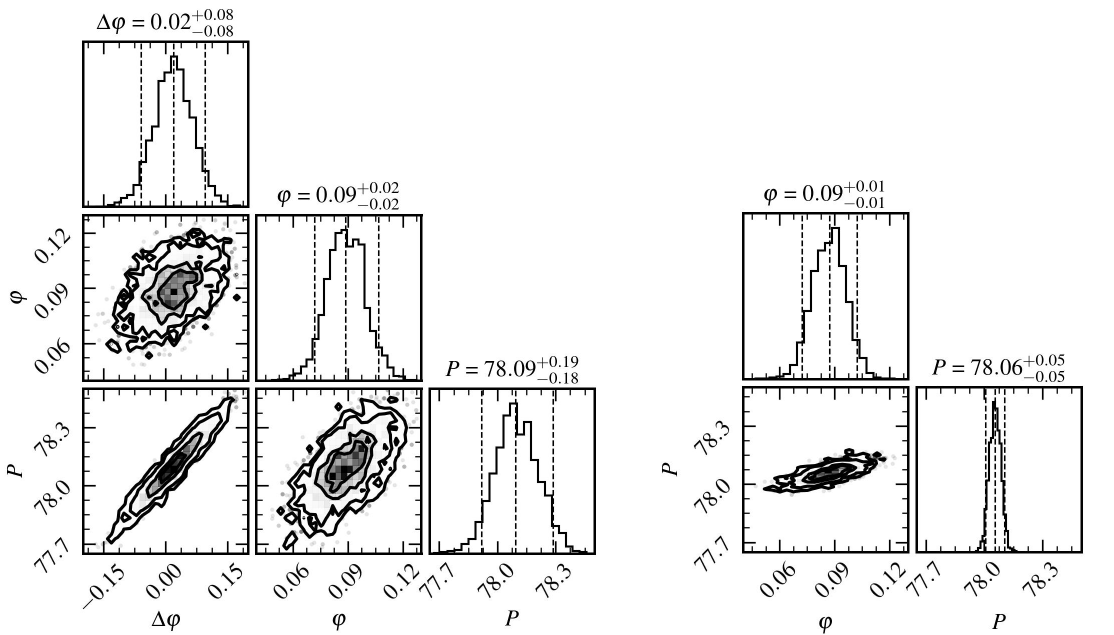}
        \caption{}
        \label{fig:jmhm_posteriors_sub}
    \end{subfigure}
\caption{The marginalised posterior distributions for the periodic component of the mixture models applied to the joint Epoch 1 and 2 light curve, where the phase-jump parameter is denoted by $\Delta \varphi$, initial phase by $\varphi$, and period by $P$. Panels on the left and right are the marginalised posteriors for the phase-jump model variant and the phase-coherent model variant, respectively; {\bf panels (a)} the sinusoid model variant; {\bf panels (b)} the second-harmonic model variant. Above each parameter histogram is given the fully marginalised $90\%$-credible interval ($0.05$, $0.50$, $0.95$ quantiles), and the dashed vertical lines in the parameter histograms visually display the corresponding quantiles. The 2D contours for each parameter pair circumscribe, from outwards in, the central $3\sigma$, $2\sigma$, $1\sigma$, and peak $0.5\sigma$ density of sample points. For ease of comparison between the model variants, the displayed parameter ranges are kept the same for the parameters these variants have in common.}
    \label{fig:model_posteriors}
\end{figure*}

To test whether the periodic signal phase is truly coherent across the intervening low-flux state between Epochs 1 and 2, we constructed phase-jump variants of our mixture models, thus enabling direct model comparison with their phase-coherent counterparts (from \S\ref{sec:epoch12-analysis}) through the Bayes factors. The phase-jump models include an additional parameter, $\Delta\varphi$, representing the offset between the initial phase in Epoch 1, given by $\varphi_f$ (and $\varphi_h$ for the second-harmonic model variant), and in Epoch 2, now given by $\varphi_f + \Delta\varphi$ (and $\varphi_h + 2\Delta\varphi$ respectively)\footnote{With our Fourier-phase convention, a rigid shift of the underlying phase profile by $\Delta \varphi$ changes the phase of the $n^\mathrm{th}$ harmonic by $n \Delta \varphi$.}. We sampled $\Delta\varphi$ uniformly over a wrapped $[-0.5, 0.5]$ interval. The resulting marginalised posterior distributions of each model variant for the phase-jump parameter, initial phase, and period are shown in Figure~\ref{fig:model_posteriors}.

Overall, Figure~\ref{fig:model_posteriors} shows that there is a good agreement in the parameter values for all model variants, including between the phase-jump and phase-coherent variants. In particular, the central $0.5\sigma$ peak of the phase-jump parameter distribution contains the phase-aligned $\Delta \varphi = 0$ case. Going from the phase-coherent to the phase-jump models, the main effect of the phase-jump parameter is to widen the constraints on the period, i.e. introducing greater uncertainty in $P$, which can be seen from the much narrower $90\%$ credible intervals in the phase-coherent model panels (right side of Figure~\ref{fig:model_posteriors}). The tight correlation between $\Delta \varphi$ and $P$ in the phase-jump models also highlights a clear degeneracy, namely that over the large gap (of many $\sim 78~\mathd$ cycles) separating the two epochs, a small error in the period accumulates as a noticeable phase drift in the predicted signal, which can be realigned to the data through phase adjustment ($\Delta \varphi \neq 0$) during the gap, and vice versa.

Formal model comparison between the phase-jump and phase-coherent variants yields $\Delta \ln Z \approx 0.74$ for the sine models, and $\Delta \ln Z \approx -2.20$ for the second-harmonic models, where positive values would favour the respective phase-jump model. Neither comparison reaches the threshold typically considered decisive. In particular, for the second-harmonic model, which is itself strongly preferred over the pure sine model, the Bayesian evidence slightly favours the phase-coherent variant.

The marginalised phase-jump posteriors provide a complementary constraint on any possible phase discontinuity between the epochs. For the second-harmonic model, the posterior is centred close to $\Delta \varphi = 0$, with a $90\%$ credible interval of $[-0.06, 0.09]$ and corresponding median of $\Delta \varphi \approx 0.02$. The phase-coherent case lies within the region of highest posterior probability, although non-zero phase offsets remain permitted by the data. The strong correlation between $P$ and $\Delta \varphi$ reflects the expected degeneracy across the long observational gap: small changes in the assumed period accumulate into a phase offset between the epochs and can be compensated by a non-zero $\Delta \varphi$. Therefore, the present data provide no evidence requiring a phase jump across the low-flux interval, while the preferred second-harmonic model itself slightly favours a phase-coherent interpretation.

\section{Discussion}
\label{sec:discussion}
NGC5907 ULX-1 returned to a high-flux state (Epoch 2; 2020--2023) after extended intervals in a low-flux state from 2017--2020. We performed a timing analysis on the full XRT light curve through Epoch 2, starting with a search for super-orbital periodicity. We found an independent $\sim 78~\mathd$ periodicity at $> 3\sigma$ significance (searching the period window of interest $70 - 90~\mathrm{d}$; see \S\ref{sec:l-statistic}) that is close to the original super-orbital period detected by \cite{walton2016}. However, the Epoch 2 light curve showed substantially greater flux variability (see Figure~\ref{fig:full-lc}), which necessitated a more sophisticated approach to characterise the signal.

We used Bayesian mixture models \citep{hogg2010} to probabilistically separate observations that follow the periodic modulation from lower-flux outliers, without imposing an arbitrary count-rate threshold. The inferred mixture parameters reflect the increased prevalence of intermediate-flux observations in Epoch 2. In the Epoch 1 analysis, the outlier component accounts for $\sim 10\%$ of observations and has a characteristic count-rate $\sim 10^{-2}~\mathrm{cts~s}^{-1}$. When Epoch 2 is included, the fraction of outlier observations increases substantially to $\sim 40\%$ of all observations, while the characteristic count-rate actually decreases to $\sim 6 \times 10^{-3}~\mathrm{cts~s}^{-1}$. This simultaneous increase in the proportion and decrease in the count-rate indicates the outlier component is not simply absorbing a large number of relatively modest departures from the high-flux periodic profile (as may be suggested from the Epoch 1 inference only). Instead, it suggests the outlier component is identifying an intermediate-flux state that becomes prominent in Epoch 2. However, we caution that the constant outlier component is deliberately simple, and its inferred characteristic count-rate should not be interpreted as establishing a physical property of the intermediate-flux state itself.

Motivated by the FRED-like phase-profile found in previous analysis (see \S\ref{sec:l-statistic} and \citealt{walton2016}), we allowed for flexibility in the phase-profile shape by testing two variants of the periodic modulation component: a simple sinusoidal model and a model incorporating a second-harmonic. Both the Epoch 1 reanalysis (\S\ref{sec:epoch1-reanalysis}) and joint analysis of the Epoch 1 and 2 (\S\ref{sec:epoch12-analysis}) showed that the second-harmonic model variant is decisively favoured over the simple sinusoidal model ($\Delta \ln Z > 5$), producing a more strongly peaked profile consistent with the FRED-like shape previously reported. The joint analysis yields a more tightly constrained common period, with $P = 78.06 \pm 0.05~\mathd$ for the second-harmonic model (cf. $P = 78.60^{+0.26}_{-0.25}~\mathd$ in \S\ref{sec:epoch1-reanalysis}), indicating a periodic signal in Epoch 2 that reinforces rather than interferes with the Epoch 1 periodicity, once the deviating intermediate-flux observations are accounted for.

After establishing the presence of a consistent periodicity across epochs, we directly tested whether the super-orbital modulation maintained phase-coherence across the $\sim 14$ cycle gap by introducing a phase-jump parameter ($\Delta \varphi$) between the two epochs. The marginalised posterior distribution for $\Delta \varphi$ favours values close to zero (see \S\ref{sec:phase-coherence-analysis}). Although the model comparison is not formally decisive (with $\Delta \ln Z \approx -2.20$ for the phase-jump model in the second-harmonic case), a detailed examination of the marginalised posteriors reveals consistent support for phase coherence: the posterior for $\Delta \varphi$ peaks near zero, $\Delta\varphi$ and $P$ show a degeneracy consistent with phase-coherent signals, and the phase-coherent models yield significantly tighter period constraints. Thus, we find no evidence requiring a phase jump across the 2017--2020 off-state, with the current constraints favouring phase coherence.

\subsection{Implications for Precession Models}
\label{sec:physical-implications}
A range of physical mechanisms have been proposed to drive super-orbital modulations in X-ray binaries \citep[see e.g.][]{kotze2012}, which we categorise here by the origin of the driving torque. Mechanisms acting on the inner disc are governed by properties of the accretor: the Lense-Thirring period is set by the compact object spin and also by the total mass accretion rate $\dot{m}_0$, as this directly governs the extent of the super-critical flow \citep{middleton2018, middleton2019}; the free precession period is set by the spin period and the ellipticity \citep{jones2001, vasilopoulos2020}; radiation-driven warping is tied to the central luminosity \citep{pringle1996}. Mechanisms acting from the outer disc are instead governed by properties of the binary, with tidal forcing (on a disc tilted with respect to the orbital plane) by the companion (together with the related stream-impact torques; \citealt{shakura1999}) producing a precession with a period determined by the mass ratio, the orbital separation, and the outer disc truncation radius \citep{katz1973, larwood1998}. Alternatively, the driving torque may originate from a bound third body, whose secular perturbations can force precession of the inner orbital plane and disc on a period determined by the mass and orbit of the tertiary \citep{offner2022}.

For NGC~5907~ULX-1, we disregard two mechanisms before a more detailed examination with the timing results. First, radiation-driven warping requires the warp to be excited from within the super-critical flow, yet no such warping is seen to develop in 3D RMHD simulations \citep{jiang2014}. Second, a bound third body is disfavoured on dynamical grounds: the secular precession induced by a tertiary depends on the orbital period and orbital ellipticity, but the observed $\sim 78~\mathd$ periodicity would result in an unstable triple system \citep{mardling2001}. We focus on considering the implications of our timing results to the three remaining precession mechanisms in the following subsections.

\subsubsection{Lense-Thirring Precession}
\label{sec:lense-thirring-precession}
We start by considering the Lense-Thirring precession model in more detail, as the stable clock together with the intervening low-flux state provides a particularly good test of this scenario \citep{vasilopoulos2020}. According to the model proposed by \cite{middleton2018}, the super-orbital modulation arises from precession of the geometrically thick super-Eddington disc (and also the wind) as a solid-body, driven by frame-dragging torques that are communicated outwards from the inner disc as bending waves. The precession timescale depends sensitively on the radial extent of this super-critical flow, and for a magnetised neutron star with an inner disc truncated at $R_\mathrm{in} = R_m$ can be written as
\begin{align}
P_\mathrm{LT} \approx 26 P_\mathrm{spin} I_{45}^{-1} R_{m,8}^3 \left[ \frac{\left(R_\mathrm{sph} / R_m \right)^3 - 1}{\ln (R_\mathrm{sph} / R_m)} \right]~\left( \frac{R_\mathrm{out}}{R_\mathrm{sph}} \right)^2~\mathd,
\label{eq:lense-thirring-precession-timescale}
\end{align}
where $P_\mathrm{spin}$ is the neutron star spin period in seconds, $I_{45}$ is the moment of inertia in units of $10^{45}~\mathrm{g}~\mathrm{cm}^{2}$, $R_{m,8}$ is the magnetospheric radius in the units of $10^8~\mathrm{cm}$, $R_\mathrm{sph} \propto \dot{M}_0$ is the spherization radius \citep{shakura1973, poutanen2007}, and $R_\mathrm{out}$ is the outer radius of the precessing solid-body system, which may include the outflowing winds extending beyond $R_\mathrm{sph}$ \citep{poutanen2007, middleton2019}.

The validity of this precession model depends on the frame-dragging torque dominating over both the magnetic torque, which is induced by the (misaligned) neutron star magnetic field, and the tidal torque from the companion \citep[][]{middleton2018}. The magnetic requirement may be satisfied by a weak field or -- likely more relevantly for this source given the field has been inferred to be relatively strong, e.g. \cite{israel2017, chashkina2019, gaoJie2021, brice2021, furst2023} -- by effective shielding associated with the disc thickness \citep{middleton2018}. For the tidal requirement, we found the Lense-Thirring torque to be several orders of magnitude larger than the tidal torque for the configurations relevant to NGC~5907~ULX-1 (see appendix \ref{app:torque-comparison} for details). In addition and crucially, the geometrically thick disc structure, on which the Lense-Thirring torque acts, only exists for radii $R < R_\mathrm{sph}$, thus requiring $R_\mathrm{sph} > R_m$.

Under the interpretation that the low-flux interval, which is concurrent with a secular spin-down, represents the source in propeller \citep[][]{furst2023}, the latter condition above serves as a particularly stringent test. Since the source had undergone sustained and rapid spin-up throughout the preceding high-flux state (and is therefore expected to be far from spin-equilibrium; see \citealt{furst2023}), the transition into propeller is most likely driven by a reduction in the outer mass supply. In the typical linear super-critical mass-loss prescription \citep[i.e. self-regulation by outflows][]{shakura1973}, a decreasing outer mass supply principally causes $R_\mathrm{sph} \propto \dot M_0$ to contract towards a relatively fixed $R_m$ (although the advective solutions of \citealt{chashkina2019} reintroduce a comparatively mild dependence of $R_m$ on $\dot M_0$). Only once the super-critical flow disappears ($R_\mathrm{sph} < R_m$), does a subsequent reduction of the mass supply drive $R_m$ out beyond the co-rotation radius, triggering the propeller effect. With the disappearance of the super-critical flow, the Lense-Thirring precession modelled by \cite{middleton2018} is expected to be disrupted, and there is no mechanism within the model by which a reformed super-critical flow in Epoch~2 would retain the precession phase from Epoch~1.

A loss of phase connection with the Epoch~1 ephemeris is also expected even if some super-critical flow persists during the low-flux state. The radial extent of the super-critical flow, set by $R_\mathrm{sph} \propto \dot M_0$, would contract as the mass supply falls, which corresponds to a shortening of the Lense-Thirring precession timescale. For a fixed $R_\mathrm{out} / R_\mathrm{sph}$, equation~(\ref{eq:lense-thirring-precession-timescale}) gives $P_\mathrm{LT} \propto R_\mathrm{sph}^3 \left[ (1 - (R_m / R_\mathrm{sph})^3)/\ln (R_\mathrm{sph} / R_m) \right]$. Over a $\sim 3$ year low-flux interval ($\approx 14$ cycles of a $\sim 78~\mathd$ modulation), a shorter $P_\mathrm{LT}$ than $78~\mathd$ would accumulate a different number of cycles and hence would again likely result in a phase offset upon return to the high-flux state in Epoch~2, whereas the results from \S\ref{sec:phase-coherence-analysis} show a narrow posterior of the phase offset around $0$ (see Figure~\ref{fig:model_posteriors}).

Therefore, the apparent phase connection (see \S\ref{sec:analysis}) poses a challenge to the existing model. For the preferred second-harmonic profile, allowing an arbitrary phase offset gives $\Delta \ln Z \approx -2.20$ relative to the phase-coherent model. The Bayes factor is $e^{\Delta \ln Z} \approx 0.11$, such that the phase-jump model receives only $\approx 1:9$ of the evidence of the phase-coherent model. For equal prior odds, this corresponds to a posterior model probability of $\sim 10\%$ for the phase-jump model. While this does not decisively exclude a coincidental phase alignment, the current timing data favour an uninterrupted super-orbital clock across an interval in which the structure undergoing Lense-Thirring precession in this interpretation is expected either to evolve substantially or to disappear altogether. A further high-flux epoch with a similar number of high-flux cycles as in Epochs 1 and 2 (see \S\ref{sec:data}) would provide a stronger independent test of this interpretation. Extrapolation of the same ephemeris over an additional long baseline would substantially reduce the small remaining possibility that the present agreement in phase results from coincidental realignment after the low-flux state.

\subsubsection{Neutron Star Free Precession}
\label{sec:free-precession}
An alternative model invokes free precession of the neutron star as a possible driver for the super-orbital modulations. Since free precession is inherent to the neutron star's free-body dynamics, rather than relying on the presence of a super-Eddington disc, it is more naturally able to act as a stable, uninterrupted clock over varying accretion rates. For the stellar body precession to be free given the application of an accretion torque, the accretion torque must not significantly reorient the neutron star's total angular momentum over a single precession cycle. The spin evolution measured by \cite{furst2023} gives a characteristic angular-momentum change timescale $P_\mathrm{spin} / |\dot P_\mathrm{spin}| \sim 5 \times 10^8~\mathrm{s}$, which is nearly two orders of magnitude longer than the observed $\sim 78~\mathd$ modulation. If the transverse torque is comparable to or smaller than the measured spin-up component, the stellar angular momentum changes direction only slightly over one precession cycle.

A deformation (along one axis for a biaxial body) of the rigid neutron star crust that is misaligned with the spin-axis gives rise to free precession \citep{jones2001}. For an observed free precession period, $P_\mathrm{free}$ in units of d, and spin period, $P_\mathrm{spin}$ in units of s, the required ellipticity, $\epsilon = \delta I / I$ is \begin{align}\epsilon \approx 1.16 \times 10^{-5} \frac{1}{\cos\chi}\frac{P_\mathrm{spin}}{P_\mathrm{free}}, \end{align} where $\chi$ is the angle of misalignment between the spin-axis and deformation axis. Taking the observed $\sim 78~\mathd$ super-orbital period as the free precession period and $P_\mathrm{spin} \sim 1~\mathrm{s}$ (and assuming the misalignment is small, so $\cos\chi \sim 1$) yields an effective ellipticity $\epsilon \sim 10^{-7}$.

Following \cite{vasilopoulos2020} and as a check of the ellipticity parameter for this source, we estimated the surface magnetic field strength from $\epsilon$, using models of crustal deformations induced by strong magnetic fields. The \cite{lander2009} model yields a high surface magnetic field strength estimate $B_\mathrm{surf} \gtrsim 8 \times 10^{13}~\mathrm{G}$, which is stronger than, but of the same order of magnitude as, the high $B$-field estimates of \cite{furst2023} from the accretion solution. Alternative models \citep{lander2013, lander2014}, also used by \cite{vasilopoulos2020}, can result in weaker surface magnetic field estimates: $B_\mathrm{surf} \gtrsim 5 \times 10^{12}~\mathrm{G}$, if the value of the so-called `microscopic' magnetic field, related to the quantization of the magnetic flux \citep{vasilopoulos2020}, at the centre of the star is set as $10^{16}~\mathrm{G}$\footnote{A similarly strong surface magnetic field to the \protect\cite{lander2009} model can be obtained by scaling this `microscopic' magnetic field to $10^{17}~\mathrm{G}$, which is not implausible given the existence of $10^{14}~\mathrm{G}$ surface fields in magnetars.}. Notably, these remain stronger than the estimates of the low $B$-field solutions by \cite{furst2023} but consistent with the high $B$-field solutions which are independently preferred by other considerations.

Obtaining stronger surface magnetic fields than accretion solution estimates is not altogether surprising. Large uncertainties remain in the disc-magnetosphere coupling for super-critical accretion flows (since most models focus on coupling with a \citealt{shakura1973} thin-disc, e.g. \citealt{gaoJie2021}), and otherwise a stronger inferred surface magnetic field may be due to the presence of higher-order poloidal components \citep[see][]{brightman2018, middleton2019a, brice2021}. Such higher-order field components were initially suggested as a way to reconcile the required magnetic field strengths to produce super-Eddington accretion column luminosities while avoiding the propeller regime in NGC~5907~ULX-1 \citep{israel2017}.

The required ellipticity need not arise solely from magnetic stresses within the neutron star. Accreting material channelled onto the magnetic poles may also produce a mass quadrupole, and the large accumulated mass potentially makes this contribution relevant in ULXPs. For an energy release of $\sim 10^{20}~\mathrm{erg~g}^{-1}$, an intrinsic accretion luminosity of $10^{41}~\mathrm{erg~s}^{-1}$ sustained for three years would imply an accreted mass of $\sim 5 \times 10^{-5}~\solarM$, although this estimate for NGC~5907~ULX-1 depends on the time-averaged luminosity and geometric beaming. The surviving deformation depends on how this material is redistributed and confined. As matter spreads equatorwards under its own weight, it compresses the frozen-in magnetic field into an equatorial belt that can support a polar mountain \citep{payne2004, melatos2005}. Continued accumulation need not produce proportional growth of the ellipticity, since the lateral spreading can limit further growth as the mountain approaches a saturated configuration. For an initial field of approximately $3 \times 10^{12}~\mathrm{G}$, the degenerate-matter mountain models of \cite{priymak2011} yield saturated ellipticities $|\epsilon|\sim10^{-8}-10^{-6}$, which brackets the value required for the observed $P_\mathrm{free}$. Although these results demonstrate that accretion can produce the modest quadrupole required here, they do not establish its magnitude or evolution under the field strengths and accretion rates expected for this source (and in the ULXP regime generally). Moreover, a prolate polar mass excess can oppose the oblate deformation induced by a poloidal field when their symmetry axes coincide, making the net ellipticity, and hence the field estimate inferred from it, dependent on both contributions.

A remaining requirement for the free precession scenario is that the changing orientation of the neutron star body must be communicated to whatever structure produces the observed super-orbital modulation. If the apparent luminosity originates as direct accretion column emission, the free precession itself already can result in a super-orbital modulation through a changing line-of-sight with respect to the spin axis. If instead the apparent luminosity is produced primarily by geometric beaming from a super-critical disc or projection effects relating to the emitting surfaces of the disc, the disc must be reoriented by the precessing stellar body on timescales much shorter than $P_\mathrm{free}$. \cite{lai1999} showed that a magnetic dipole misaligned with both the spin axis of the neutron star (as required for pulsations) and the (equilibrium) plane of the disc exerts torques that drive a precession about the spin axis and a warp of the inner disc relative to the spin axis. For the high $B$-field accretion solutions of \cite{furst2023} (and extrapolating to the case of a geometrically thick disc, see \citealt{middleton2018}), these torques are sufficiently strong to reorient the disc on the order of $\sim 10^4~\mathrm{s}$ or less ($\ll 78~\mathd \approx 10^6~\mathrm{s}$), and thus enable the disc to effectively track the orientation of the precessing stellar body. We speculate that these two cases could be observationally distinguished in principle. Column-dominated and beaming-dominated emission may produce distinct spectral evolution over super-orbital phase, e.g. in the relative variation of the hard pulsed component and the softer disc or wind continuum across the cycle (hints of which were noted by \citealt{furst2017, dauser2017}).

\subsubsection{Spin-Period Evolution}
\label{sec:spin-period-evolution}
In both the Lense-Thirring induced precession (\S\ref{sec:lense-thirring-precession}) and free precession (\S\ref{sec:free-precession}) scenarios, the precession period is directly proportional to the spin-period of the neutron star, which changes appreciably over several super-orbital cycles due to the large secular spin-up rates $|\dot{P}| \gtrsim 10^{-9}~\mathrm{s~s}^{-1}$. During Epoch 1 alone (2014--2017, $\sim 14$ cycles of the $\sim 78~\mathd$ period), the spin-period decreased from $1.14~\mathrm{s}$ to $0.95~\mathrm{s}$ \citep{furst2023}, corresponding to a fractional spin-up of $\approx 17\%$. Linear tracking of the spin-period by the super-orbital period would show up as a clear decrease from the $90\%$ credible interval upper bound of $78.86~\mathd$ (\S\ref{sec:epoch1-reanalysis}) to $\approx 65.45~\mathd$ over Epoch 1. This expected drift exceeds the same inferred posterior width of the super-orbital period ($\pm 0.25~\mathd$, which accounts for a $\sim 0.3\%$ variation of the median; see \S\ref{sec:epoch1-reanalysis}).

We tested this expectation directly with a model in which the instantaneous super-orbital period is forced to track the measured secular spin evolution, $P_\mathrm{sup}(t) \propto P_\mathrm{spin}(t)$ (see Appendix~\ref{app:spin-tracking} for further details). From Bayesian model comparison, the spin-tracking model is strongly disfavoured relative to the corresponding constant-period second-harmonic model. Thus, the apparent stability of the inferred super-orbital period (specifically in Epoch 1) cannot be explained simply as the constant-period model finding a compromise value across an intrinsically evolving signal. A model that explicitly imposes the cumulative phase evolution expected from linear tracking of the neutron star spin is decisively disfavoured relative to the constant-period model by the Epoch 1 data.

The issue relating to the spin-period evolution applies equally to both scenarios, and neither scenario admits a straightforward resolution. For Lense-Thirring precession, the linear proportionality with the spin-period evolution becomes incompatible with the prescriptions for the accretion torque (see \S\ref{sec:lense-thirring-precession}). For the free precession model, this constraint requires an ad-hoc evolution in the effective ellipticity that compensates the spin-up phase to within the $\sim 0.3\%$ variation of the period posterior (from the Epoch~1 analysis; see \S\ref{sec:epoch1-reanalysis}). The insensitivity of the super-orbital period to the spin-period evolution is a difficulty common to both scenarios, and ultimately motivates consideration of a precession driver independent of both the mass accretion rate \textit{and} the accretor spin.

\subsubsection{Tidally Forced Precession}
\label{sec:tidal-disc-precession}
Tidally forced precession of a tilted accretion disc by the donor is a candidate driver that is sensitive only to the orbital geometry, sidestepping difficulties of a variable $\dot{m}_0$ (cf. Lense-Thirring \S\ref{sec:lense-thirring-precession}) and evolution of the spin-period (cf. neutron star free precession \S\ref{sec:spin-period-evolution}). In this scenario, the orbit-averaged quadrupole of the companion's gravitational potential produces a radially dependent torque acting on each disc annulus \citep{katz1973}. Provided disc warp communication is sufficiently rapid across the entire disc so that it precesses approximately as a rigid body, the retrograde precession period is obtained from averaging the tidal torque acting on all disc annuli \citep{larwood1998}. For a disc surface-density profile $\Sigma \propto r^{-p}$, this yields \begin{align} \frac{P_\mathrm{orb}}{P_\mathrm{prec}} = \frac{3}{4} k_p \frac{q}{\sqrt{1 + q}} \left( \frac{R_d}{a}\right)^{3/2} \cos \delta,\; k_p = \frac{5/2 - p}{4 - p}, \label{eq:tidal-precession} \end{align} where $\delta$ is the tilt angle of the disc with respect to the orbital plane, $q = M_\mathrm{c} / M_\mathrm{NS}$ is the mass ratio of the companion to the neutron star, $a$ is the orbital separation, and $R_d$ is the radius of the outer disc (cf. $R_\mathrm{out}$). The outer disc is truncated tidally at $R_d = \eta R_\mathrm{L}(1/q)$, where typically $\eta \approx 0.6 - 0.9$ \citep[see][]{paczynski1977, papaloizou1977, larwood1998}, and $R_\mathrm{L}$ is the Roche lobe radius of the neutron star, which is well approximated using the formula by \cite{eggleton1983}. The coefficient $k_p$ accounts for the disc structure (itself actually dependent on $\dot{m}_0$) but is only weakly sensitive to the assumed surface-density profile: $k_p$ remains bound between $0.40$ and $0.625$ across a wide range of profiles $0 \leq p \leq 3/2$.

Since equation (\ref{eq:tidal-precession}) admits a number of possible solutions (in $\delta$, assuming a reasonable truncation factor $\eta$, e.g. $\approx 0.85$) for the $P_\mathrm{orb} \approx 5.7~\mathd$ of \cite{belfiore2024}, instead we check the necessary condition that the outer disc precesses as a rigid body. This requires the tidal torque to be communicated across the disc (radius $R_d$) within a precession timescale $\omega_\mathrm{prec}^{-1}$. The timescale of this communication is governed by the mean Mach number at the outer edge \citep{larwood1998}, \begin{align} \mathcal{M} := v_\mathrm{K} / c_\mathrm{s} = R_d \Omega_\mathrm{K} / c_s. \label{eq:mach-number} \end{align} For a disc in hydrostatic equilibrium with half-height $H$, the sound speed is $c_\mathrm{s} = H \Omega_\mathrm{K}$, so $\mathcal{M} = (H/R_d)^{-1}$ can separately be evaluated from the disc structure equations \citep{frank2002}. The mode of communication, and hence the precise condition, depends on the value of the $\alpha$-viscosity in the disc. In the wave-like regime, when $\alpha < \mathcal{M}^{-1}$, the torque is communicated by bending waves travelling at $\approx \tfrac{1}{3} c_\mathrm{s}$ \citep{papaloizou1983, papaloizou1995}, yielding the condition $R_d / (\tfrac{1}{3} c_\mathrm{s}) \lesssim \omega_\mathrm{prec}^{-1}$ for rigid-body precession. Using $\Omega_\mathrm{orb} / \Omega_\mathrm{K} = (1+q)^{1/2} (R_d/a)^{3/2}$, this condition can be written in terms of a maximum Mach number, \begin{align} \mathcal{M} \lesssim \frac{1}{3} \left( \frac{P_\mathrm{prec}}{P_\mathrm{orb}} \right) \left(1 + q \right)^{-1/2} \eta^{-3/2} \left( \frac{R_\mathrm{L}}{a} \right)^{-3/2}. \label{eq:rigid-body-wave} \end{align} In the diffusive regime, when $\alpha > \mathcal{M}^{-1}$, the torque is instead communicated via diffusion of the warp, with viscosity $\nu_2 = c_s H / 2 \alpha$ \citep{papaloizou1983}. The rigid-body precession condition is then $R_d^2 / \nu_2 \lesssim \omega_\mathrm{prec}^{-1}$, and the analogous upper bound for the Mach number is given by \begin{align} \mathcal{M} \lesssim \left[ \frac{1}{2\alpha} \left( \frac{P_\mathrm{prec}}{P_\mathrm{orb}} \right) (1 + q)^{-1/2} \eta^{-3/2} \left( \frac{R_\mathrm{L}}{a} \right)^{-3/2} \right]^{1/2}. \label{eq:rigid-body-diffusive} \end{align}

For the \cite{belfiore2024} orbital solution (and adopting $M_\mathrm{NS} = 1.4~\solarM,\, M_\mathrm{c} = 10~\solarM$, and $\eta \approx 0.85$), the observed $P_\mathrm{prec} / P_\mathrm{orb} \approx 13.8$ sets a wave-regime maximum Mach number $\mathcal{M} \lesssim 19$ from equation~(\ref{eq:rigid-body-wave}), which is only weakly sensitive to the mass ratio. To estimate the disc aspect ratio, $H/R_d$, we adopt the gas-pressure-supported disc solution of \cite{frank2002} -- likely relevant for the outer disc -- which uses a Kramers opacity prescription. For the reference mass-supply rate used in Appendix~\ref{app:torque-comparison} and $\alpha = 0.1 - 0.2$, this gives $H/R_d = \mathcal{M}^{-1} \gtrsim 0.1$, with a weak dependence on viscosity ($\mathcal{M} \propto \alpha^{1/10}$) and mass-supply rate ($\mathcal M \propto \dot M^{-3/20}$). In the following, we conservatively adopt $\mathcal M \approx 10$, which also accommodates mass-supply rates a factor of a few lower. Note that this is an illustrative estimate only: the applicability of the opacity prescription and the effects of irradiation on the outer-disc structure have not been assessed in detail. Under this particular disc model, the estimated Mach numbers satisfy the wave-communication criterion (in either the wave-like or the diffusive regime) over the physically plausible parameter range considered here.

For a fixed $\mathcal{M} \approx 10$, the conditions (\ref{eq:rigid-body-wave}) and (\ref{eq:rigid-body-diffusive}) correspond to bounds on the viscosity: the wave-like requirement $\alpha < \mathcal{M}^{-1}$ gives $\alpha \lesssim 0.1$, while inverting equation~(\ref{eq:rigid-body-diffusive}) extends the validity of rigid-body precession into the diffusive regime ($\alpha \gtrsim 0.1$) to $\alpha \lesssim 0.28$. Effective viscosities inferred from the outburst light curves of black hole low-mass X-ray binaries reach $\alpha \sim 0.2-1$ \citep{tetarenko2018}, which already exceeds the wave-like limit in this case, though the lower end of the range remains below the diffusive bound. The measured $\alpha$ are degenerate with mass loss through the disc winds, and whether comparable $\alpha$-viscosity applies across the very different mass-transfer rates and disc structures appropriate for the super-critical flow inferred in ULXPs remains uncertain. Nevertheless, under the assumptions adopted here, our estimates identify the conditions under which rigid-body precession is supported. The origin of the required disc tilt, its survival against dissipative alignment with the orbital plane, and its coupling to the inner flow all remain to be resolved.

One potential diagnostic for the tidally forced precession mechanism is the associated nodding of the disc, i.e. the response of the tilted outer disc to the time-varying component of the tidal torque, which is observed in both SS433 and Her~X-1 \citep{katz1982}. For retrograde precession, the nodding period is $(2/P_\mathrm{orb} + 1/P_\mathrm{prec})^{-1} \approx 2.7~\mathd$ for NGC~5907~ULX-1. As a preliminary test, we extended the L-statistic search down to this period, but found the periodogram to be dominated by noise, with no clear peak near the predicted period. However, the typical interval between the \swift observations is longer than the nodding period, which severely limits the sensitivity of this search. In addition, if the super-orbital modulation is produced by precession of the inner flow (where the X-ray emission may be geometrically beamed), any nodding must be communicated inwards from the outer disc to also influence the observed flux. The change in the inner flow orientation then may not be sufficiently large to be detectable in the X-ray emission itself, even with denser sampling of the light curve. This potential difficulty of a detection is in contrast to SS433, where the jets provide a direct kinematic tracer of the nodding through the moving optical emission lines \citep{katz1982}, and to Her~X-1, where the nodding is imprinted in the X-rays because the high inclination of the system allows the outer disc rim to obscure the neutron star \citep{katz1982, levine1982, shakura1999}. Thus, establishing the absence of nodding would require both more densely sampled observations and a physical model for the nodding amplitude communicated to the inner flow.

\subsection{Broader Implications and Future Work}
\cite{townsend2020} reported an approximate linear relation with ratio $P_\mathrm{sup} / P_\mathrm{orb} \approx 22.9$ across ULXPs, Be/X-ray binaries, and Roche-lobe-overflow supergiant X-ray binaries spanning a broad range of orbital periods. The \cite{belfiore2024} orbital solution gives $P_\mathrm{sup} / P_\mathrm{orb} \approx 13.8$ for NGC~5907~ULX-1, comparable to the value for SS433 ($P_\mathrm{sup} / P_\mathrm{orb} \approx 12.4$; \citealt{margon1984}) -- a Galactic super-critical source viewed close to edge-on and widely argued to be an analogue of the ULXs \citep{begelman2006, poutanen2007, fabrika2015, middleton2021}. In addition, the $\sim 162~\mathd$ precession of SS433 itself shows a stable mean $P_\mathrm{prec}$ over decades, with only cycle-to-cycle phase jitter, as expected for companion-forced precession \citep{katz1973, davydov2008, cherepashchuk2018}. However, the empirical relation reported by \cite{townsend2020} exhibits substantial scatter relative to the period measurement uncertainties and combines variability associated with accretion discs around compact objects as well as circumstellar discs around Be donors, which need not share the same physical driver. Thus, similar period ratios do not necessitate a common precession mechanism.

Like SS433, NGC~5907~ULX-1 maintains a super-orbital period that is stable in the mean, and the narrowness of its joint epoch posterior distinguishes it from the other ULXPs with measured super-orbital modulations. In M82~X-2, Lomb-Scargle periodograms yield periods of $61.0~\mathd$ and $56.5~\mathd$ at different observing epochs \citep{brightman2019}, while in M51~ULX-7 the super-orbital period was initially measured at $\sim 39~\mathd$ \citep{vasilopoulos2020, brightman2020}, with a tentative indication of a $\sim 49~\mathd$ period at an earlier epoch \citep{vasilopoulos2020}, before shifting to $\sim 44.2~\mathd$ in later monitoring \citep{brightman2022}; both modulations have accordingly been characterised as quasi-periodic. In contrast, our joint epoch Bayesian analysis of NGC~5907~ULX-1 (see \S\ref{sec:epoch12-analysis}) shows a posterior width of only $\pm 0.05~\mathd$, which is narrower by a factor of $\sim 5$ than the single-epoch result ($\pm 0.25~\mathd$; \S\ref{sec:epoch1-reanalysis}). If the underlying period drifted across the observational epochs, as would generally be expected for a quasi-periodic modulation, then fitting a single-period model to both epochs would produce a posterior at least as broad as the single-epoch result, reflecting the range of instantaneous periods. Posterior narrowing is instead the expected outcome when a stable periodic signal is repeatedly measured over a longer baseline.

Another useful source for comparison with NGC~5907~ULX-1 is the well-studied Her X-1 -- a sub-Eddington accreting neutron star ($L_\mathrm{X} \sim 5 \times 10^{37}~\cgslum$, i.e. $\sim 0.3~L_\mathrm{Edd}$; \citealt{wolff2016}) with a persistent super-orbital modulation, and so also included in the \cite{townsend2020} sample. Its $\sim 35~\mathd$ super-orbital clock has persisted for $\sim 55$ years with a mean period close to $20.5~P_\mathrm{orb}$, albeit with appreciable phase excursions and $\sim 1\%$ changes in the local mean period \citep{staubert2013, leahy2020, staubert2026}. Notably, the clock did not remain phase-connected across the $602~\mathd$ anomalous low-flux period of 1999--2000. During this episode, which coincided with a strong spin-down, the cycles shortened to $\approx 19~P_\mathrm{orb}$, and the clock accumulated an offset of $\sim 0.7$ of a cycle relative to the preceding ephemeris \citep{staubert2009, staubert2026}; a phase jump of this size in NGC~5907~ULX-1 would be well outside the $90\%$ credible interval of $\Delta \varphi$ (\S\ref{sec:phase-coherence-analysis}). Unlike NGC~5907~ULX-1, the fractional change to the spin period of Her X-1 is only $\sim 10^{-4}$ since discovery ($\dot P_\mathrm{spin} \sim -10^{-13}~\mathrm{s~s}^{-1}$; \citealt{klochkov2009}), so its super-orbital clock cannot test the linear dependence on the spin period that is expected under free precession. Instead, under the free precession interpretation, the $\sim 1\%$ variations in the super-orbital period require changes in the precession geometry (the wobble angle) at $\sim$ constant spin \citep{postnov2013}. In NGC~5907~ULX-1, by contrast, the super-orbital period remained stable despite an $\approx 17\%$ secular spin-up during Epoch~1 \citep{furst2023}, which would require such changes to compensate the spin evolution precisely (\S\ref{sec:spin-period-evolution}).

If the super-orbital modulation arises from tidally forced precession that extends into the inner flow, this would also constrain the dynamical coupling between the inner and outer disc. In Appendix~\ref{app:torque-comparison} we show that, for the compact flow geometries relevant to NGC~5907~ULX-1, the magnitude of the tidal torque acting directly on the inner region is negligible compared to the expected frame-dragging torque, which strengthens the torque-hierarchy argument of \cite{middleton2018}. However, the dominance of the Lense-Thirring torque over the direct tidal torque on the inner flow does not imply that this region is able to precess independently of the outer disc. Precession of the outer disc (which is instead dominated by the tidal forces) can be communicated inwards through angular-momentum exchange at $R_\mathrm{sph}$. The GRMHD simulations of \cite{bollimpalli2022} illustrate how the transition from a thin outer disc to a radiatively-dominated thick inner disc need not result in a decoupling of their motion, which is implicitly assumed in previous calculations of the Lense-Thirring precession period, where the precessing body comprises only the super-critical region and its outflows \citep{middleton2018, middleton2019}. If the coupling is sufficiently effective, precession of the inner flow would be part of the tidally forced precession of the entire disc. The observed flux modulation would still be due to the changing orientation of the inner flow and its outflows, through changes in geometric beaming and possibly the absorption and scattering along the line of sight. We caveat that this is only a qualitative description, and that establishing this behaviour for a super-critical, magnetically truncated neutron star disc requires a global treatment of its warp dynamics, which is beyond the scope of this paper.

With a well-constrained super-orbital ephemeris now established for NGC~5907 ULX-1, which has a number of deep observations by \xmm and \textit{NuSTAR}, it becomes possible to investigate how the X-ray spectral properties evolve as a function of super-orbital phase precisely. If the super-Eddington disc and wind precess as a solid-body (as in SS433) in the theoretically expected way \citep{dauser2017, middleton2018, middleton2019}, the effective viewing angle of/through the wind cone changes over a super-orbital cycle. In the super-critical wind picture, phases viewed more directly down the funnel should show a stronger, harder contribution from the inner accretion flow, while at larger effective inclinations the harder emission is increasingly scattered out of the line of sight and Compton down-scattered, increasing the relative contribution from the soft wind components \citep{middleton2015}. Wind absorption/emission features should also become more prominent as the line of sight increasingly intercepts the outflow \citep{middleton2015a}. Broadband super-orbital-phase-resolved spectroscopy with \xmm and \textit{NuSTAR} would be a direct probe of the super-critical disc geometry \citep[for a preliminary analysis, see][]{furst2017}, as well as the beaming predictions of \cite{king2009}.

Furthermore, we separated an intermediate-flux state from the high-flux state through Bayesian mixture modelling (\S\ref{sec:bayesian}). This intermediate-flux state appears to form a separate population to the low-flux state associated with the propeller regime. Tentative evidence for its distinct nature comes from the inferred characteristic count-rate of the outlier component (\S\ref{sec:epoch12-analysis}), whose indicative luminosity using the conversion factor (\S\ref{sec:data}) is $\sim 10^{40}~\mathrm{erg~s}^{-1}$ and thus higher than the critical propeller luminosity ($\sim 10^{39}~\mathrm{erg~s}^{-1}$) inferred by \cite{furst2023}. However, we caution that this should not be treated as an accurate measure of the characteristic luminosity, since no attempt was made in our analysis to accurately model the intermediate-flux state. Regardless of its precise luminosity, the intermediate-flux state may reflect a change in the structure of the super-critical flow, such as increased obscuration by the outflow or reduced geometric beaming, or a change in the accretion regime of the inner flow. These possibilities would be expected to produce different changes in the broadband spectral components, as well as in the pulsed fraction and pulse profile. Thus, broadband spectroscopy and pulse analysis of observations sampling the high-flux and intermediate-flux populations could distinguish between them, which we leave for future work.

\section{Summary and Conclusions}
\label{sec:conclusion}
We have presented a timing analysis of more than a decade of \swift XRT monitoring of NGC~5907~ULX-1 with the aim of identifying the origin of its $\sim 78~\mathd$ super-orbital modulation, and in particular whether the underlying precession clock is governed by the inferred mass accretion rate (Lense-Thirring precession of the inner disc), the neutron star spin (free precession of the neutron star), or the binary orbit (tidally forced precession of the outer disc).

Using Bayesian mixture models that fit a periodic component and an outlier component to the per-observation binned \swift XRT counts, we recovered the $\sim 78~\mathd$ super-orbital periodicity reported in the literature \citep{walton2016} across both the 2014--2017 and 2020--2023 high-flux epochs. In the latter epoch, we also found a frequently occurring intermediate-flux state that is not described by the super-orbital modulation. Analysing both high-flux epochs jointly yields a tightly constrained period posterior of $P = 78.06 \pm 0.05~\mathd$, with a fast-rise-exponential-decay-like phase profile decisively favoured over a simple sinusoid. Crucially, the marginalised posterior for a phase-jump parameter, introduced between these high-flux epochs, peaks near zero and a formal model comparison disfavours the inclusion of a phase-jump, supporting the scenario of an uninterrupted clock.

This apparent phase-coherence is difficult to reconcile with a clock that depends on the accretion rate. The Lense-Thirring period scales sensitively with the mass accretion rate ($P_\mathrm{LT} \propto \dot{m}_0^3$; \citealt{middleton2018}), which would have changed by factors of several during the decline into the intervening propeller episode, severely disrupting any phase-connection between the epochs. Free precession of the neutron star instead provides a clock insensitive to the accretion state. However, both mechanisms predict a precession period that linearly tracks the neutron star spin period, which decreased by $\sim 17\%$ in Epoch~1 \citep{furst2023}. The corresponding drift in the predicted super-orbital period would be far in excess of the period posterior width. This compounds the difficulties for Lense-Thirring precession in this particular source, and requires the free precession scenario to invoke an effective ellipticity that evolves in step with the spin-up to keep $P_\mathrm{prec}$ $\sim$ constant.

Tidally forced precession of a tilted outer disc offers a compelling alternative in light of the limitations discussed for the other mechanisms. Its period has no explicit dependence on the neutron star spin, although changes in the disc structure, outer radius, or tilt could affect the precession clock. Using the orbital solution of \cite{belfiore2024} and an illustrative outer-disc model, we find that the necessary warp-communication condition can be satisfied for a range of $\alpha$-viscosities. This result remains conditional on the adopted disc structure and transport prescription, particularly the uncertainties in the opacity and the effects of irradiation. The origin and maintenance of the required tilt, and its coupling to the inner emitting flow remain to be resolved. With these caveats, we suggest that tidally forced precession is the mechanism most naturally consistent with the apparent stable clock. Our results therefore motivate further investigation of the tidal forcing interpretation, including hydrodynamical modelling.

Finally, the well-constrained super-orbital ephemeris established here enables phase-resolved broadband spectroscopy with \xmm and \nustar, offering a direct test of the precessing super-critical flow geometry. We leave this as future work.

\section*{Acknowledgements}
We thank the anonymous referee for their careful reading and constructive comments, which helped improve the manuscript.

NB and DJW acknowledge support from the Science and Technology Facilities Council (STFC; grant code ST/Y001060/1).

CS and RS acknowledge funding from the Italian Space Agency, contract ASI/INAF n. I/004/11/6, and financial support from the Bando Ricerca Fondamentale INAF 2024 Large Grant "Timing the Ultra Luminous X-ray Pulsars (TULiP)".

NAW acknowledges financial support from the Centre national d’études spatiales (CNES), France (ROR: \url{https://ror.org/04h1h0y33}) within the framework of the XMM-Newton mission.

This work made use of data supplied by the UK Swift Science Data Centre at the University of Leicester, and also made use of the XRT Data Analysis Software (XRTDAS) developed under the responsibility of the ASI Science Data Center (ASDC), Italy.

This work has been partially supported by the ASI-INAF program I/004/11/6.


\section*{Data Availability}

The \textit{Swift} XRT data analysed in this work are publicly available from the UK Swift Science Data Centre (\url{https://www.swift.ac.uk/swift_live/}) and the High Energy Astrophysics Science Archive Research Center (HEASARC; \url{https://heasarc.gsfc.nasa.gov}). The per-observation light curve can be reproduced with the online \textit{Swift} XRT processing pipeline (\url{https://www.swift.ac.uk/user_objects/}; \citealt{evans2007, evans2009}) using the source position and settings given in \S\ref{sec:data}.


\bibliographystyle{mnras}
\bibliography{../../../bib/bib} 


\appendix
\section{Check of Posterior Prediction}
\label{app:check-joint}

\begin{figure*}
	\centering
	\includegraphics[width=\linewidth]{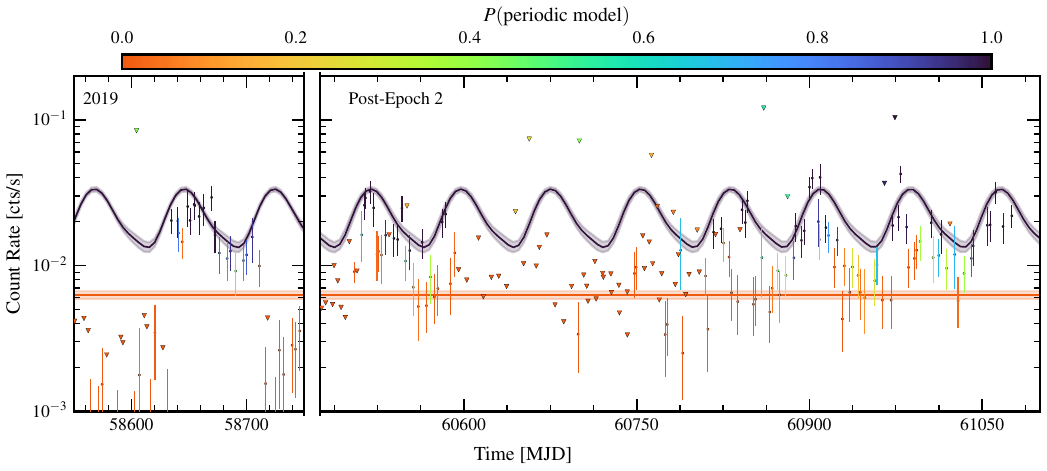}
\caption{Posterior predictions of the second-harmonic mixture model, from the joint analysis of Epochs 1 and 2 (\S\ref{sec:epoch12-analysis}), extrapolated to the isolated 2019 (left) and post-Epoch~2 (right) intervals. These observations were not included as part of the inference, so they do not influence the model parameter posteriors. Light curve data points are shaded according to the marginalised posterior probability of belonging to the periodic model (see colour bar). Upper limits, solid lines and shaded regions are as in Figure~\ref{fig:epoch12-profile}.}
\label{fig:extrapolated-profile}
\end{figure*}

Although the isolated 2019 and post-Epoch~2 high-flux cycles are too few in number (\S\ref{sec:data}) to be used in an independent test of phase-coherence, we use them for a heuristic check of the joint ephemeris (\S\ref{sec:epoch12-analysis}). Figure~\ref{fig:extrapolated-profile} shows the extrapolation of the phase-coherent second-harmonic model to these intervals (neither of which was included in the inference). By visual inspection, the extrapolated profile is broadly consistent for both the isolated 2019 and post-Epoch~2 high-flux cycles. On this basis, there is no clear indication of a persistent phase offset from the joint ephemeris. However, we caution that this is not a rigorous phase-coherence analysis, and is only meant to be illustrative of the consistency.

\section{Comparison of Tidal and Lense-Thirring Torques}
\label{app:torque-comparison}

Validity of the Lense-Thirring model requires the frame-dragging torque to be the dominant driver of the precession, in particular over the tidal torque from the companion (\S\ref{sec:lense-thirring-precession}). \cite{middleton2018} assessed this condition by comparing the magnitude of the two torques on the precessing inner region (their equation 8). Here we derive the ratio of the two torques and investigate its dependence on the accretion disc geometry.

We consider a precessing flow extending from $R_\mathrm{in}$ to $R_\mathrm{out}$ with surface density $\Sigma = \Sigma_\mathrm{in} (R / R_\mathrm{in})^{-p}$, tilted by an angle $\beta$ with respect to the neutron star spin and by $\delta$ with respect to the orbital plane. An annulus of width $\mathd R$, rotating at Keplerian angular velocity $\Omega_\mathrm{K} = (GM/R^3)^{1/2}$, carries angular momentum $\mathd L = 2\pi \Sigma R^3 \Omega_\mathrm{K}\, \mathd R$. Frame dragging induces a prograde nodal precession of each annulus with angular frequency $\omega_\mathrm{LT} = 2GJ/(c^2 R^3)$, where $J=2\pi I / P_\mathrm{spin} = a_* G M^2 / c$ is the neutron star angular momentum, so the total Lense-Thirring torque is given by \citep{fragile2007} \begin{align} \tau_{\mathrm{LT}} &= \sin\beta \int_{R_\mathrm{in}}^{R_\mathrm{out}} \omega_\mathrm{LT}\, \mathd L \nonumber \\ &= \frac{4\pi G J (GM)^{1/2}}{c^2} \sin\beta \int_{R_\mathrm{in}}^{R_\mathrm{out}} \Sigma R^{-3/2}\, \mathd R. \label{eq:torque-lt} \end{align} The orbit-averaged quadrupole of a companion, with mass $M_\mathrm{c}$ and separated from the neutron star by a distance $a$, induces a retrograde nodal precession of each annulus with angular frequency $\omega_\mathrm{tid} = \tfrac{3}{4} (G M_\mathrm{c} / a^3) \cos\delta / \Omega_\mathrm{K}$ \citep{katz1973, papaloizou1995, larwood1998}, giving \begin{align} \tau_\mathrm{tid} &= \sin\delta \int_{R_\mathrm{in}}^{R_\mathrm{out}} \omega_\mathrm{tid}\, \mathd L \nonumber \\ &= \frac{3\pi}{2} \frac{G M_\mathrm{c}}{a^3} \sin\delta \cos\delta \int_{R_\mathrm{in}}^{R_\mathrm{out}} \Sigma R^3\, \mathd R. \label{eq:torque-tidal} \end{align}

For a flow with total angular momentum $L = \int \mathd L$, the rigid-body precession periods are $P_\mathrm{LT}=2\pi L\sin\beta/\tau_\mathrm{LT}$ and $P_\mathrm{tid}=2\pi L\sin\delta/\tau_\mathrm{tid}$. Setting $p=-1/2$, $R_\mathrm{in}=R_m$ and $R_\mathrm{out}=R_\mathrm{sph}$, equation~(\ref{eq:torque-lt}) recovers the inflow limit of equation~(\ref{eq:lense-thirring-precession-timescale}). As a check, applying equation~(\ref{eq:torque-tidal}) to the outer disc only, with $R_\mathrm{out}=R_d$ and a negligible inner radius, recovers equation~(\ref{eq:tidal-precession}) for the surface-density profiles considered in \S\ref{sec:tidal-disc-precession}.

\begin{figure}
	\centering
	\includegraphics[width=\columnwidth]{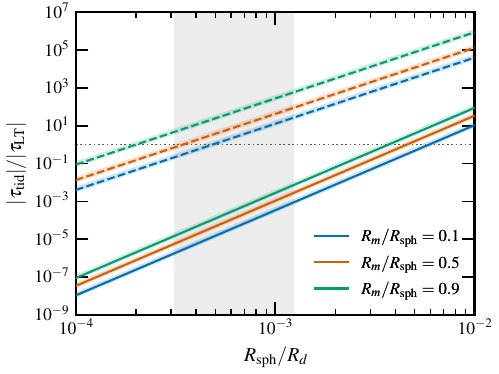}
	\caption{Ratio of the tidal torque to the Lense-Thirring torque acting on the super-critical inner flow (at radii between $R_m$ and $R_\mathrm{sph}$), as a function of $R_\mathrm{sph}/R_d$, where $R_d=0.85R_\mathrm{L}$ is the tidally truncated outer-disc radius (see \S\ref{sec:tidal-disc-precession}). The horizontal dotted line denotes equal torque magnitudes. In each set, the lines from top to bottom correspond to super-critical regions of different sizes, $R_m/R_\mathrm{sph}=0.9$, $0.5$ and $0.1$, respectively. Solid lines show equation~(\ref{eq:torque-ratio}); dashed lines show the ratio according to equation~8 of \protect\cite{middleton2018}, evaluated using the same Keplerian binary separation. We use a fiducial $I_{45}=1.5$, with the shaded bands surrounding each line spanning $I_{45}=1-2$ at the fixed accretion flow geometry; $M_\mathrm{NS}=1.4~\solarM$; $M_\mathrm{c}=10~\solarM$; $P_\mathrm{spin}=1.14~\mathrm{s}$; $P_\mathrm{orb}=5.6585~\mathd$ \protect\citep{belfiore2024}; and $\sin\delta\cos\delta/\sin\beta=1$. The grey band spans a factor of $\tfrac12$ to $2$ of the reference mass-supply rate inferred from the material torque \protect\citep{ghosh1978} and the adopted linear mass-loss prescription \protect\citep{shakura1973}, using $\dot P_\mathrm{spin}=-2.04\times10^{-9}~\mathrm{s\,s^{-1}}$ from Epoch~1 \protect\citep[see the corresponding epoch 2 results reported by][]{furst2023}, $I_{45}=1.5$ and $R_m/R_\mathrm{sph}=0.5$. This gives $\dot M_{0,\mathrm{ref}}\approx 1.94\times10^{20}~\mathrm{g\,s^{-1}}$ and $R_{\mathrm{sph,ref}}/R_d\approx6.18\times10^{-4}$. The grey band is an illustrative supply range, rather than a confidence interval or a sequence of self-consistent super-critical accretion solutions.}
	\label{fig:torque-ratio}
\end{figure}

In the following, setting $p=-1/2$, and expressing the relevant distances in units of the gravitational radius, namely $r:=Rc^2/GM$ for the disc radii and $d:= ac^2/GM$ for the binary separation, the ratio of equations~(\ref{eq:torque-tidal}) and (\ref{eq:torque-lt}) is \begin{align} \frac{\tau_\mathrm{tid}}{\tau_\mathrm{LT}} = \frac{\sin\delta\cos\delta}{\sin\beta}\, \frac{M_\mathrm{c}}{M}\, \frac{r_\mathrm{out}^{9/2}}{12\, a_*\, d^3}\, \frac{1 - (r_\mathrm{in}/r_\mathrm{out})^{9/2}}{\ln (r_\mathrm{out}/r_\mathrm{in})}. \label{eq:torque-ratio} \end{align} The sensitivity to $r_\mathrm{out}$ reflects the growth of the tidal perturbation with radius, while the $d^{-3}$ dependence reflects its quadrupolar nature. Equation~(\ref{eq:torque-ratio}) differs from equation~8 of \cite{middleton2018}, which gives a ratio proportional to $m_\mathrm{c}r_\mathrm{out}^{7/2}/[d^2a_*m^{5/2}\ln(r_\mathrm{out}/r_\mathrm{in})]$, where $m=M/M_\odot$ and $m_\mathrm{c}=M_\mathrm{c}/M_\odot$. At fixed $R_\mathrm{in}/R_\mathrm{out}$ and binary parameters, the ratio (\ref{eq:torque-ratio}) scales as $R_\mathrm{out}^{9/2}/a^3$, whereas equation~8 of \cite{middleton2018} scales as $R_\mathrm{out}^{7/2}/a^2$. This difference arises from the treatment of the companion's gravity. Only the differential (tidal) part of the companion's potential exerts a torque on the flow about the neutron star, since the uniform part of its gravitational acceleration acts equally on the neutron star and the flow (so is absorbed into the orbital motion itself). The tidal acceleration across an annulus scales as $GM_\mathrm{c}R/a^3$, giving a torque per unit mass $\propto GM_\mathrm{c}R^2/a^3$ and hence the $R_\mathrm{out}^{9/2}/a^3$ dependence of equation~(\ref{eq:torque-ratio}). The scalings of equation~8 of \cite{middleton2018} instead correspond to a torque per unit mass $\propto GM_\mathrm{c}R/a^2$, i.e. the full gravitational force of the companion acting on a lever arm $R$, which exceeds the tidal torque by a factor $\sim a/R_\mathrm{out}$.

Figure~\ref{fig:torque-ratio} shows both of these torque ratio expressions, taking $R_\mathrm{in}=R_m$ and $R_\mathrm{out}=R_\mathrm{sph}$ (i.e. the super-critical flow radii for a magnetised neutron star), across a range of $R_\mathrm{sph}$, which we normalise to units of the tidally truncated outer disc $R_d = 0.85 R_\mathrm{L}$. At the reference radius $R_\mathrm{sph}/R_d \sim 6\times10^{-4}$, the integrated torque ratio spans approximately $10^{-5}-10^{-4}$ across the plotted geometries and moments of inertia. Thus, tidal forcing is negligible compared to the frame-dragging torque, whereas equation~8 of \cite{middleton2018} would give torques of comparable magnitude for the same configuration (dashed lines in Figure~\ref{fig:torque-ratio}). Although the two expressions differ quantitatively, our result reinforces the conclusion of \cite{middleton2018} that direct tidal forcing need not prevent the Lense-Thirring precession of the compact super-critical flow, and extends the range of flow sizes over which the frame dragging dominates.

\section{Spin-Tracking Model}
\label{app:spin-tracking}
Both Lense-Thirring precession and neutron star free precession predict an explicit linear dependence of the precession period on the neutron star spin period (see \S\ref{sec:spin-period-evolution}). To test the corresponding phase evolution directly, we constructed a model in which the instantaneous super-orbital period tracks the secular spin evolution.

Over Epoch 1, we approximate the spin evolution using a linear ephemeris, \begin{align} P_\mathrm{spin}(t) = P_{\mathrm{spin}, 0} + \dot P_\mathrm{spin}\, (t - t_0), \nonumber \end{align} with $P_{\mathrm{spin}, 0} = 1.13743~\mathrm{s}$ at MJD 56847.95, and the measured $P_\mathrm{spin} = 0.94579~\mathrm{s}$ at MJD 57936.0 giving $\dot P_\mathrm{spin} \approx -2.0 \times 10^{-9}~\mathrm{s~s}^{-1}$ \citep{furst2023}. We then parameterise the super-orbital period as \begin{align} P_\mathrm{sup}(\tau) = P_0 (1 + k \tau), \nonumber \end{align} where $\tau = t - t_0$, $P_0 = P_\mathrm{sup}(\tau = 0)$ is the super-orbital period at the model reference epoch time $t_0$, and $k = \dot P_\mathrm{spin} / P_\mathrm{spin}(t_0)$. The observable consequence  of this period evolution is the accumulated phase, which we calculate as the number of super-orbital cycles elapsed since the reference epoch time: \begin{align} \Phi(\tau) = \int_0^\tau \frac{1}{P_\mathrm{sup}(\tau')}~\mathd \tau' = \frac{\ln\left( 1 + k \tau \right)}{P_0 k}. \label{eq:accumulated-phase} \end{align} 

We replaced the constant-period phase term in the second-harmonic mixture model, defined in equation~(\ref{eq:harmonic-model}), with the accumulated phase term given by equation~(\ref{eq:accumulated-phase}). The fundamental and second-harmonic phases therefore become $2\pi\left[ \Phi(\tau) + \varphi_f \right]$ and $2\pi\left[ 2\Phi(\tau) + \varphi_h\right]$, respectively. The resulting spin-tracking model has the same number of free parameters as the corresponding constant-period second-harmonic model, since both $P_{\mathrm{spin},0}$ and $\dot P_\mathrm{spin}$ are known independently. Applied to the Epoch 1 light curve and performing a Bayesian model comparison yields $\Delta \ln Z \approx 22.6$ in favour of the constant-period model. Therefore, the Epoch 1 data decisively disfavours the cumulative phase evolution that is expected if the super-orbital period linearly tracks the measured neutron star spin evolution.


\bsp	
\label{lastpage}
\end{document}